\documentclass[12pt]{article}
\usepackage[utf8]{inputenc}
\usepackage[letterpaper,margin=1in]{geometry}
\usepackage{multirow}
\usepackage{amssymb}
\usepackage{amsmath}
\usepackage{graphicx}
\graphicspath{{figures/}}
\usepackage{apacite}

\usepackage{natbib}
\usepackage{array}
\usepackage{float}
\usepackage{placeins}
\usepackage{setspace}
\usepackage[hidelinks]{hyperref}
\usepackage{xcolor}
\hypersetup{
  pdftitle={Bridging the Single-Trial and Two-Trial Paradigms for Drug Approval: A Bayesian Perspective on the Evidentiary Strength of Effectiveness},
  pdfauthor={Chunyi Zhang, Suyu Liu, Ying Yuan},
  pdfkeywords={Bayesian evidence mapping; confirmatory evidence; pivotal trials; posterior probability of effectiveness; substantial evidence of effectiveness}
}
\usepackage{titlesec}
\usepackage{booktabs}
\titlelabel{\thetitle.\quad}

\makeatletter
\newcommand{\panelref}[2]{%
  \begingroup
  \protected@edef\@currentlabel{\thefigure#2}%
  \label{#1}%
  \endgroup
}
\makeatother

\begin{document}
\pdfbookmark[1]{Abstract}{abstract}
\begin{center}
{\fontsize{14.4}{19}\selectfont\bfseries
Bridging the Single-Trial and Two-Trial Paradigms\\
for Drug Approval: A Bayesian Perspective on the\\
Evidentiary Strength of Effectiveness\par}
\vspace{1.15em}
{\large Chunyi Zhang$^{1,2}$, Suyu Liu$^{2}$, and Ying Yuan$^{2,*}$\par}
\vspace{0.65em}
{\small
$^1$Graduate School of Biomedical Sciences,\\
The University of Texas Health Science Center at Houston,\\
Houston, TX 77030, USA\\[0.35em]
$^2$Department of Biostatistics, The University of Texas MD Anderson Cancer Center,\\
Houston, TX 77030, USA\\[0.45em]
$^*$Corresponding author, \href{mailto:yyuan@mdanderson.org}{yyuan@mdanderson.org}\par}
\end{center}

\vspace{0.35em}
\begin{center}
\textbf{Abstract}
\end{center}
\begin{spacing}{1.17}
\noindent Substantial evidence of effectiveness has traditionally been established through two independent, adequate and well-controlled clinical investigations. An alternative pathway relying on one such investigation plus confirmatory evidence has become increasingly prominent in recent years. In June 2026, the U.S. Food and Drug Administration (FDA) issued revised draft guidance further clarifying the circumstances in which this approach may satisfy the substantial evidence standard. These developments raise a practical statistical question: when can a single trial provide statistical evidence of effectiveness comparable in strength to that from two independent trials? To address this question, we propose a Bayesian evidence-mapping framework based on the posterior probability of effectiveness (PPE), defined as the posterior probability that a treatment effect satisfies a prespecified efficacy criterion. Expressed on a probability scale, PPE naturally summarizes the strength of statistical evidence and provides a common basis for comparing the two evidentiary paradigms. For binary, continuous, and time-to-event endpoints, we derive mappings under homogeneous and heterogeneous treatment-effect settings. Numerical examples based on representative clinical trial configurations illustrate the resulting evidence mappings. Prospectively, the framework can translate prespecified PPE thresholds for a conventional two-trial strategy into corresponding requirements for a single-trial strategy, thereby informing trial design. Retrospectively, it can support reviewers in comparing the observed strength of statistical evidence across development strategies. As single-trial development strategies become more common, the proposed framework offers a complementary quantitative tool to help realize their full potential.
\end{spacing}

\vspace{0.3em}

\clearpage
\doublespacing
\section{Introduction}
According to Section 505(d) of the Federal Food, Drug, and Cosmetic Act (FD\&C Act), approval of a new drug by the U.S. Food and Drug Administration (FDA) requires substantial evidence of effectiveness. Historically, the conventional approach for generating such evidence has been to conduct two adequate and well-controlled clinical trials, commonly referred to as the \emph{two-trial paradigm}. Under this paradigm, replication across two independent trials provides an important safeguard against false positive conclusions and strengthens the overall evidentiary basis for regulatory approval.

Advances in our understanding of biological processes, together with the increasing availability of high-quality clinical and real-world data, have transformed the evidentiary landscape for drug development. In response to these advances, in June 2026, the FDA released revised draft guidance on demonstrating substantial evidence of effectiveness \citep{fda2026substantial}. The guidance provides a framework under which sponsors may rely on a single adequate and well-controlled clinical investigation, together with confirmatory evidence, to satisfy the statutory substantial evidence of effectiveness standard defined in Section 505(d) of the FD\&C Act. We refer to this as the \emph{single-trial paradigm}. Importantly, the guidance indicates that when the single-trial paradigm is used, the results should be ``clinically and statistically highly persuasive'' and cautions that ``a single trial with hypothesis testing at the common one-sided 0.025 significance level may not adequately limit the probability of false positive effectiveness conclusions.'' These considerations raise a fundamental statistical question: under what conditions can the evidentiary strength of a single pivotal trial be considered comparable to that of two independent pivotal trials?

The objective of this article is to develop a Bayesian quantitative framework for addressing this question. Specifically, within the Bayesian framework, we seek to characterize the relationship between the strength of evidence generated by the two paradigms and to identify the level of statistical stringency required for a single pivotal trial to provide evidence comparable in strength to that generated by two independent pivotal trials.

As emphasized in the FDA guidance, the evidentiary strength of effectiveness depends on many factors. These include key aspects of the design, conduct, and analysis of the adequate and well-controlled clinical investigation(s); the clinical and statistical persuasiveness of the results; and the characteristics of the overall development program. Regulatory decisions necessarily incorporate these broader clinical and scientific considerations, and statistical evidence alone does not determine the regulatory conclusion. Nevertheless, a quantitative framework for comparing the evidentiary strength generated under the two paradigms can provide a useful foundation for trial planning, statistical design, interpretation of results, and reproducibility. It can also help clarify how the conventional evidentiary strength associated with replication across two pivotal trials might be calibrated when a development program instead relies on a single pivotal trial with confirmatory evidence.

Several previous studies have examined the evidentiary relationship between the single-trial and two-trial paradigms from a frequentist perspective. \citet{huque2005} considered alternative statistical strategies to the conventional requirement for two independently significant trials, including approaches for combining evidence across studies. \citet{Zhan2023} revisited the two-trial paradigm as a regulatory reference standard and examined the statistical requirements under which a single pivotal trial might provide a comparable level of evidence. More recently, \citet{Held2024} characterized the two-trial requirement through combined significance criteria and rejection regions, allowing evidence to be distributed more flexibly across trials. These studies provide important perspectives on the statistical stringency of the two paradigms and demonstrate that their relationship can be formally compared using frequentist criteria. However, because these comparisons are primarily expressed in terms of significance levels, \(p\)-values, rejection regions, or related operating characteristics, they do not provide a directly interpretable probability-scale measure of the evidentiary strength of effectiveness. In particular, \(p\)-values are measures of compatibility between the observed data and a specified null hypothesis under repeated sampling and are not measures of the probability that the treatment is effective. Consequently, a smaller \(p\)-value does not have a simple probabilistic interpretation as a corresponding increase in the strength of evidence; for example, a \(p\)-value of 0.01 does not imply twice as much evidence as a \(p\)-value of 0.02. This lack of a common, directly interpretable scale motivates the development of a Bayesian framework for quantitatively comparing evidentiary strength across the two paradigms.

We consider the evidentiary relationship between the single-trial and two-trial paradigms from a Bayesian perspective, using the posterior probability of effectiveness (PPE) as a common quantitative scale for evidentiary strength. As discussed in recent FDA guidance (\citealp{fda2026substantial}, \citeyear{fda2026bayesian}), Bayesian methods, and in particular posterior probabilities, provide a coherent framework for quantifying evidence of effectiveness. For example, if the PPE is defined as the posterior probability that the treatment effect of the new drug is superior to that of the control, then a PPE of 0.90 means that, given the observed data, there is a 90\% posterior probability that the new drug is better than the control.
The PPE therefore provides a natural probability-scale measure for summarizing the strength of evidence and, importantly, a common scale on which the evidentiary strength generated by different development strategies can be compared. Under this framework, we define the single-trial and two-trial paradigms to provide equivalent evidentiary strength when they yield the same PPE. This definition allows us to quantify the evidentiary strength of effectiveness from a single pivotal trial to match the evidentiary strength generated by two pivotal trials and provides a principled basis for calibrating the statistical stringency of the single-trial paradigm against that of the two-trial paradigm.

To the best of our knowledge, this is the first work to establish the relationship between the single-trial and two-trial paradigms from a Bayesian perspective. The June 2026 revised draft guidance on demonstrating substantial evidence of effectiveness also includes posterior probability of effectiveness as an alternative measure of evidence to the classical \(p\)-value \citep{fda2026substantial}. This work therefore fills an important knowledge gap.

The remainder of this article is organized as follows. In Sections \ref{sec:homo} and \ref{sec:hetero}, we first develop the proposed framework under a homogeneous treatment-effect setting, in which the treatment effect is assumed to be common across trials, and then extend the framework to allow for between-trial heterogeneity. For each setting, we consider binary, continuous, and time-to-event endpoints and illustrate the resulting evidence mappings using representative pivotal-trial configurations. We conclude with a discussion of the practical interpretation, applications, and limitations of the proposed framework.

\section{Settings and Notation}
We consider two-arm randomized controlled trials comparing an experimental treatment (\(T\)) with a control (\(C\)). Under the conventional two-trial paradigm, let \(\Delta_j\) denote the between-arm treatment-effect estimand for pivotal trial \(j \in \{1, 2\}\). Unless otherwise specified, \(\Delta_j\) is parameterized such that larger values indicate greater efficacy (with the opposite sign convention applied when clinically appropriate). Specific definitions of \(\Delta_j\) across different endpoints are detailed below.

To quantify the evidentiary strength of effectiveness on a common scale, we evaluate the PPE. Consistent with the principles in the FDA’s 2026 Bayesian draft guidance \citep{fda2026bayesian}, the trial-specific PPE is defined as:
\[q_j = \Pr(\Delta_j > \delta \mid D_j), \qquad j = 1, 2,\]
where \(D_j\) denotes the observed data from pivotal trial \(j\), and \(\delta\) represents a prespecified minimal clinically meaningful improvement (often set to \(0\) in superiority trials). The cumulative evidence of effectiveness across both trials is summarized by the overall PPE:
\[q_{12} = \Pr(\Delta > \delta \mid D_1, D_2),\]
where \(\Delta\) is the true population-level treatment effect of the drug. We will elaborate the relationship between \(\Delta\) and (\(\Delta_1, \Delta_2\)) in subsequent sections.

The PPE has an intuitive evidentiary interpretation: it represents the posterior probability of effectiveness (i.e., that treatment \(T\) is superior to control \(C\)), given the observed data, whether derived from a single study or combined across trials. Consequently, the PPE provides an interpretable, transportable metric of evidentiary strength, serving as a natural benchmark to compare evidence between the two-trial and single-trial paradigms.

Let \(q_1^*\) and \(q_2^*\) denote the predefined regulatory success thresholds for the two trials, respectively, such that achieving \(q_1 \ge q_1^*\) and \(q_2 \ge q_2^*\) establishes substantial evidence of effectiveness to support drug approval. In practice, it is common to set $q_1^* = q_2^*$. The FDA’s 2026 Bayesian draft guidance outlines several approaches for determining \(q_1^*\) and \(q_2^*\), including calibration to control the frequentist type I error rate, direct evidentiary interpretation of the posterior probability, and benefit–risk assessments or decision-theoretic frameworks \citep{fda2026bayesian}.
For instance, when calibrated to control the frequentist false-positive rate, setting \(q_1^* = q_2^* = 1 - \alpha\) (e.g., 0.975) asymptotically controls the one-sided type I error rate at level \(\alpha\) (e.g., 0.025) per trial under standard noninformative or weakly informative priors.
Per FDA guidance, these thresholds must be prespecified during the trial design phase prior to trial initiation, which typically involves formal regulatory engagement and consensus between the sponsor and the agency.  We therefore treat \(q_1^*\) and \(q_2^*\) as fixed and known throughout, even when a single-trial paradigm is ultimately adopted for drug development and regulatory approval.

Now, consider the single-trial paradigm yielding data \(D_S\), with the between-arm treatment-effect estimand \(\Delta_S\). The corresponding PPE is:\[q_S = \Pr(\Delta_S > \delta \mid D_S).\]By definition, a single trial provides evidentiary equivalence to the two-trial paradigm if \(q_S = q_{12}\).

Within this framework, we focus on the design setting where a sponsor plans a study under the single-trial paradigm and seeks to calibrate a decision threshold that matches the evidentiary strength required under the conventional two-trial paradigm. The central question defining the evidentiary link between the two paradigms is thus:
\begin{quote}
Given individual trial success thresholds $(q_1^*, q_2^*)$, what is the corresponding overall PPE threshold $q_{12}^*$?
\end{quote}
Equivalently, what evidentiary threshold $q_{12}^*$ must a single trial achieve to satisfy the regulatory standard of substantial evidence of effectiveness conventionally demonstrated by two independent pivotal trials?

In practice, this framework can be operationalized through the following steps: (1) engage in regulatory consultation to agree upon the thresholds $(q_1^*, q_2^*)$ sufficient to support drug approval under a two-trial paradigm, and (2) determine the corresponding equivalent threshold $q_{12}^*$ (and thus $q_S$) to govern the design, sample size calibration, and final analysis of the planned single pivotal trial.  Notably, the two-trial program is entirely hypothetical and serves solely as a regulatory reference standard; because it is never conducted, realized trial data $D_1$ and $D_2$ are neither observed nor required to calibrate $q_{12}^*$. For notational simplicity, we suppress the superscript asterisk in $(q_1^*, q_2^*)$ and $q_{12}^*$ hereafter when no ambiguity arises.

The primary methodological challenge in addressing this question is that \(q_{12}\) is generally not uniquely determined by \((q_1, q_2)\) alone, as formalized in Proposition~1 below (see \hyperlink{app-A1.2}{Appendix~A.1} for the proof).

\medskip
\noindent\textbf{Proposition 1.}
The pair of trial-level PPE values \((q_1,q_2)\) does not, in general, uniquely determine the overall PPE across both trials, \(q_{12}\). The value of $q_{12}$ depends further on the underlying likelihood contributions of the two trials.

The additional information required to determine $q_{12}$ is governed by the endpoint-specific likelihood. In the following sections, we examine binary, continuous, and time-to-event endpoints under both homogeneous (i.e., fixed) and heterogeneous (i.e., random) treatment-effect settings. Specifically, under the homogeneous fixed-effect setting, the two pivotal trials share a common treatment effect, $\Delta_1 = \Delta_2 = \Delta$, and also $\Delta_S=\Delta$. Under the heterogeneous random-effect setting, the trial-specific treatment effects are assumed to vary around a common mean effect, $\Delta$. Across all configurations, we show that the supplementary quantities needed to identify $q_{12}$ correspond directly to design parameters routinely specified in two-trial planning, most notably for sample size calculation, and the proposed framework generally does not require additional strong assumptions. This property is particularly appealing because the proposed evidence-mapping framework can be implemented without requiring the realization of trial datasets $D_1$ and $D_2$.

We further examine the monotonicity of this mapping and the conditions under which a unique matching single-trial PPE exists (see Proposition~2 and its proof in \hyperlink{app-A2.2}{Appendix~A.2}).

\section{Homogeneous Treatment Effect}
\label{sec:homo}
\subsection{Binary Endpoint}

We first consider a binary endpoint under the homogeneous treatment-effect
setting. Under the two-trial paradigm, for pivotal trial \(j\), \(j=1,2\),
let \(X_{T_j}\) and \(X_{C_j}\) denote the numbers of responders among
\(n_{T_j}\) and \(n_{C_j}\) patients randomized to the treatment and control
arms, respectively. Let \(p_{T_j}\) and \(p_{C_j}\) denote the corresponding
response probabilities, with
\[
X_{T_j}\mid p_{T_j}
\sim
\operatorname{Binomial}(n_{T_j},p_{T_j}),
\qquad
X_{C_j}\mid p_{C_j}
\sim
\operatorname{Binomial}(n_{C_j},p_{C_j}).
\]
The treatment effect is defined on the risk-difference scale as
\(\Delta_j=p_{T_j}-p_{C_j}\), where under the homogeneous setting
\(\Delta_1=\Delta_2=\Delta\). For each individual trial, we assign independent beta priors
\[
p_{T_j}\sim\operatorname{Beta}(a_0,b_0),
\qquad
p_{C_j}\sim\operatorname{Beta}(a_0,b_0),
\]
with \(a_0=b_0=1\) used in the derivations and numerical illustrations below.

For a given pair of trial-level PPE values \((q_1,q_2)\) under the two-trial paradigm, our objective is to determine the overall PPE conditional on both trials, \(q_{12}\). As noted in Proposition~1, the pair \((q_1,q_2)\) alone is insufficient to determine \(q_{12}\).
Specifically, for a binary endpoint, this additional information consists of the arm-specific sample sizes and a prespecified reference control-arm response probability \(p_{C}^{\mathrm{ref}}\) (e.g., a historical benchmark). For notational simplicity, we assume that the same reference benchmark is used for both trials. This information does not require observation of $D_1$ and $D_2$ and is routinely specified during sample size calculations.
For retrospective applications, the realized arm-specific sample sizes and responder counts are directly available from the completed trials.

Define the binomial likelihood kernel \[B(p;x,n)=p^x(1-p)^{n-x}.\] Given \((q_1,q_2)\), planned arm-specific sample sizes \((n_{T_1}, n_{C_1},n_{T_2},n_{C_2})\), and reference control response probability \(p_{C}^{\mathrm{ref}}\), the corresponding overall PPE in the two-trial setting is
\begingroup\small
\[
q_{12}
=
\frac{
\displaystyle
\int_{\delta}^{1}
\pi_0(\Delta)
\prod_{j=1}^{2}
\left[
\int_{\max(0,-\Delta)}^{\min(1,1-\Delta)}
B\!\left(
p_{C_j}+\Delta;
x_{T_j},
n_{T_j}
\right)
B\!\left(
p_{C_j};
x_{C_j},
n_{C_j}
\right)
\pi_C(p_{C_j}\mid\Delta)
\,dp_{C_j}
\right]
\,d\Delta
}{
\displaystyle
\int_{-1}^{1}
\pi_0(\Delta)
\prod_{j=1}^{2}
\left[
\int_{\max(0,-\Delta)}^{\min(1,1-\Delta)}
B\!\left(
p_{C_j}+\Delta;
x_{T_j},
n_{T_j}
\right)
B\!\left(
p_{C_j};
x_{C_j},
n_{C_j}
\right)
\pi_C(p_{C_j}\mid\Delta)
\,dp_{C_j}
\right]
\,d\Delta
}.
\]
\endgroup

Here, $\pi_0(\Delta)$ denotes the prior density of $\Delta$ induced by the independent beta priors, $\pi_C(p_{C_j}\mid\Delta)$ is the conditional prior density of $p_{C_j}$ given $\Delta$, and $x_{C_j} = n_{C_j} p_C^{\mathrm{ref}}$ is the expected response count in the control arm. We define $x_{T_j} = g_j^{-1}(q_j) \in [0, n_{T_j}]$ as the effective expected response count for the treatment arm, where $g_j^{-1}(\cdot)$ is the inverse of
\begingroup\small
\[
q_j
= g_j(x_{T_j})=
\frac{
\displaystyle
\int_{\delta}^{1}
\pi_0(\Delta)
\int_{\max(0,-\Delta)}^{\min(1,1-\Delta)}
B\!\left(
p_{C_j}+\Delta;
x_{T_j},
n_{T_j}
\right)
B\!\left(
p_{C_j};
x_{C_j},
n_{C_j}
\right)
\pi_C(p_{C_j}\mid\Delta)
\,dp_{C_j}\,d\Delta
}{
\displaystyle
\int_{-1}^{1}
\pi_0(\Delta)
\int_{\max(0,-\Delta)}^{\min(1,1-\Delta)}
B\!\left(
p_{C_j}+\Delta;
x_{T_j},
n_{T_j}
\right)
B\!\left(
p_{C_j};
x_{C_j},
n_{C_j}
\right)
\pi_C(p_{C_j}\mid\Delta)
\,dp_{C_j}\,d\Delta
}.
\]
\endgroup
When \((q_1,q_2)\) are prespecified trial-level success thresholds, the resulting \(q_{12}\) is the corresponding PPE threshold for a single-trial design. When \((q_1,q_2)\) are observed PPEs, \(q_{12}\) summarizes the observed two-trial evidence for comparison with an observed PPE under the single-trial paradigm. The derivations of $q_{12}$ and $q_j$ are provided in the \hyperlink{app-B1.2}{Appendix}.

Now, by setting $q_S = q_{12}$, where $q_S$ takes the same form as $q_j$, with all quantities replaced by those of $D_S$, we obtain equivalent statistical evidentiary strength between the one-trial and two-trial settings.  For numerical illustration, let \(n_j= n_{T_j} + n_{C_j}\) denote the total sample
size in trial \(j\). We consider the following total sample-size configurations for the two-trial paradigm: \((n_1,n_2)\in\{(200,200),(200,100),(200,400)\}\). These trial sizes were selected to reflect the range commonly observed in pivotal trials supporting regulatory approval. In an analysis of 127 clinical trials supporting FDA approval of novel cancer therapies, \citet{ladanie2020clinical} reported a median enrollment of 191 patients, with an interquartile range of 106 to 448. We therefore use 100, 200, and 400 as convenient rounded values approximating the lower quartile, median, and upper quartile of this empirical distribution. The \((200,200)\) configuration represents two equally sized trials near the empirical median, whereas \((200,100)\) and \((200,400)\) represent settings in which the second pivotal trial is smaller or larger, respectively. We use these sample-size configurations throughout the rest of this paper and assume \(1{:}1\) randomization between the treatment and control arms.

For the binary endpoint illustration, we set \(\delta=0\) and use a reference response probability of \(p_C^{\mathrm{ref}}=0.30\) for calculation. Figure~\ref{fig:binary-equivalence-curves} displays the resulting homogeneous binary evidence mapping from \((q_1,q_2)\) to \(q_{12}\) over \(q_1,q_2\in[0.950,0.999]\), and Table~\ref{tab:binary-benchmark} reports the corresponding values of \(q_{12}\) for selected trial-level PPE values. As a representative example, consider planning a single-trial program for which the agreed hypothetical two-trial benchmarks reflect a typical pivotal-trial setting of \((q_1,q_2)=(0.975,0.975)\) with planned sample sizes of \((n_1,n_2)=(200,200)\). Assuming the same design configuration described above, the corresponding single-trial PPE threshold is \(0.9976\). In another setting, such as a rare disease where more flexible evidentiary thresholds may be considered, hypothetical two-trial benchmarks of \((q_1,q_2)=(0.90,0.90)\) yield a correspondingly less stringent single-trial threshold of \(0.9677\). The mapped single-trial thresholds are slightly lower when the hypothetical two-trial program has unequal planned trial sizes. As illustrated, this mapping requires no information beyond that routinely available during sample size determination, and the resulting threshold is independent of the planned single-trial sample size, allowing the proposed framework to be readily incorporated into standard trial design.

\subsection{Continuous Endpoint}
We next consider a continuous endpoint under a homogeneous fixed treatment-effect setting. Let \(\Delta_1=\Delta_2=\Delta\) denote the common trial-specific mean treatment difference, and let \(\hat\Delta_j\) be the observed sample mean difference for trial $j$, following the summary-level normal likelihood
\[ \hat\Delta_j\mid\Delta \sim \operatorname{N}(\Delta,s_j^2), \] where \(s_j^2\) is the known sampling variance of \(\hat\Delta_j\). We assign the conjugate normal prior $\Delta\sim\operatorname{N}(m_0,\tau_0^2).$

For a given pair of PPE values \((q_1,q_2)\),
the evidence mapping additionally requires the trial-specific sampling variances \((s_1^2,s_2^2)\). At the design stage, these are typically specified from prior data, as is routinely done in power calculations, whereas in retrospective applications, they are usually reported alongside the trial results.
Given \((q_1,q_2)\) and \((s_1^2, s_2^2)\), normal--normal conjugacy yields the corresponding overall PPE:
\[ q_{12} = \Phi\left[ \sqrt{v_{12}} \left\{ \frac{\Phi^{-1}(q_1)}{\sqrt{v_1}} + \frac{\Phi^{-1}(q_2)}{\sqrt{v_2}} + \tau_0^{-2}(\delta-m_0) \right\} \right], \]
where
\(v_j=(\tau_0^{-2}+s_j^{-2})^{-1}\),
\(v_{12}=(\tau_0^{-2}+s_1^{-2}+s_2^{-2})^{-1}\),
\(\Phi(\cdot)\) denotes the cumulative distribution function of the standard normal distribution, and the trial-specific PPE is given by
\[
q_j = \Phi\left(\frac{m_j-\delta}{\sqrt{v_j}}\right),
\qquad
m_j = v_j\left(\frac{m_0}{\tau_0^2}
+ \frac{\hat\Delta_j}{s_j^2}\right).
\]
The derivations of \(q_{12}\) and \(q_j\) are provided in \hyperlink{app-B2.2}{Appendix~B.2}.
Under a sufficiently diffuse prior, as \(\tau_0^2\rightarrow\infty\), the mapping simplifies to
\begin{equation*}
q_{12}
\approx
\Phi\left\{
\frac{
s_1^{-1}\Phi^{-1}(q_1)
+
s_2^{-1}\Phi^{-1}(q_2)
}{
\sqrt{s_1^{-2}+s_2^{-2}}
}
\right\}.
\end{equation*}

Now, setting \(q_S=q_{12}\), where $q_S$ takes the same form as $q_j$, with all quantities replaced by those of $D_S$, we obtain comparable evidentiary strength between the one-trial and two-trial paradigms.  For numerical illustration, we set \(\delta=0\), \(m_0=0\), and \(\tau_0=100\). We assume a standardized outcome with unit variance in both treatment arms, which under \(1{:}1\) randomization gives \(s_j^2=4/n_j\). Figure~\ref{fig:normal-equivalence-curves} displays the resulting homogeneous continuous-endpoint evidence mapping from \((q_1,q_2)\) to \(q_{12}\) over \(q_1,q_2\in[0.950,0.999]\), and Table~\ref{tab:normal-benchmark} reports the corresponding values of \(q_{12}\) for selected pairs of two-trial PPE values. As a representative example, for aligned hypothetical two-trial thresholds of \(q_1=q_2=0.975\) with planned sample sizes \(n_1=n_2=200\), the mapping yields a corresponding single-trial threshold of \(q_{12}=0.9972\). The mapped threshold is slightly lower under unequal planned trial sizes, with \(q_{12}\approx0.9969\) for both \((n_1,n_2)=(200,100)\) and \((200,400)\).

\subsection{Time-to-Event Endpoint}
Finally, we consider a time-to-event endpoint under a Weibull proportional-hazards model, which has been shown to provide a reasonable parametric representation for phase III oncology trials \citep{plana2022cancer}.

For pivotal trial \(j\), let \(Z_{ij}=1\) denote assignment to treatment and \(Z_{ij}=0\) assignment to control, and let \(T_{ij}\) denote the observed event or censoring time. Here, let \(\Delta_j\) represent the trial-specific treatment effect on the log-hazard-ratio scale, with more negative values indicating greater treatment efficacy. Under the homogeneous setting, \(\Delta_1=\Delta_2=\Delta\), and the hazard function is
\[ h_{ij}(t\mid\lambda_j,\Delta) = \nu\lambda_j t^{\nu-1}\exp(\Delta Z_{ij}), \]
where \(\nu>0\) is the Weibull shape parameter and \(\lambda_j\) is the trial-specific baseline hazard parameter. Let \(d_{T_j}\) and \(d_{C_j}\) denote the arm-specific event counts for the treatment and control arms, respectively, with \(d_j=d_{T_j}+d_{C_j}\). We assign the priors \( \Delta\sim\operatorname{N}(m_0,\tau_0^2)\) and \( \lambda_j\sim\operatorname{Gamma}(a_\lambda,b_\lambda), \) where the gamma distribution follows the shape--rate parameterization.

For a given pair of PPE values \((q_1,q_2)\) for a time-to-event endpoint under the assumed Weibull likelihood, the evidence mapping additionally requires the arm-specific event counts \((d_{T_j},d_{C_j})\), which are typically specified during trial design based on the planned event target and assumptions about the allocation of events between arms. For retrospective applications, these are typically reported alongside the trial results.

Given \((q_1,q_2)\) and \((d_{T_1},d_{C_1},d_{T_2},d_{C_2})\), the overall PPE  is

\[
q_{12}
=
\frac{
\displaystyle
\int_{-\infty}^{\delta}
\phi(\Delta;m_0,\tau_0^2)
\prod_{j=1}^{2}
\left\{
e^{d_{T_j}\Delta}
\left[
1+e^\Delta r_j
\right]^{-(a_\lambda+d_j)}
\right\}
\,d\Delta
}{
\displaystyle
\int_{-\infty}^{\infty}
\phi(\Delta;m_0,\tau_0^2)
\prod_{j=1}^{2}
\left\{
e^{d_{T_j}\Delta}
\left[
1+e^\Delta r_j
\right]^{-(a_\lambda+d_j)}
\right\}
\,d\Delta
},
\]
where \(\phi(\cdot)\) denotes the normal density function. Let \(Y_{T_j}\) and \(Y_{C_j}\) be the arm-specific sums of \(T_{ij}^{\nu}\), as defined in \hyperlink{app-B3.2}{Appendix~B.3}. The transformed exposure ratio is \(r_j=Y_{T_j}/(b_\lambda+Y_{C_j})\). For fixed event counts and an attainable \(q_j\), set \(r_j=h_j^{-1}(q_j)\), where \(h_j\) is defined by
\[
q_j
= h_j(r_j)=
\frac{
\displaystyle
\int_{-\infty}^{\delta}
\phi(\Delta;m_0,\tau_0^2)
e^{d_{T_j}\Delta}
\left[
1+e^\Delta r_j
\right]^{-(a_\lambda+d_j)}
\,d\Delta
}{
\displaystyle
\int_{-\infty}^{\infty}
\phi(\Delta;m_0,\tau_0^2)
e^{d_{T_j}\Delta}
\left[
1+e^\Delta r_j
\right]^{-(a_\lambda+d_j)}
\,d\Delta
}.
\]
The derivations of \(q_{12}\) and \(q_j\) are provided in \hyperlink{app-B3.2}{Appendix~B.3}.

As previously, by setting \(q_S=q_{12}\), where $q_S$ takes the same form as $q_j$, with all quantities replaced by those of $D_S$, we obtain comparable evidentiary strength between the one-trial and two-trial paradigms. For numerical illustration, we set \(\delta=0\), \(\nu=1.2\), \(m_0=0\), \(\tau_0=2\), and \(a_\lambda=b_\lambda=0.001\). We assume no censoring and \(1{:}1\) randomization, so that \(d_{T_j}=d_{C_j}=n_j/2\). Figure~\ref{fig:weibull-equivalence-curves} displays the resulting homogeneous time-to-event evidence mapping from \((q_1,q_2)\) to \(q_{12}\), and Table~\ref{tab:weibull-benchmark} reports the corresponding values of \(q_{12}\) for selected trial-level PPE values. As a representative example, for aligned hypothetical two-trial benchmarks of \(q_1=q_2=0.975\) with planned sample sizes \(n_1=n_2=200\), the mapping yields a corresponding single-trial threshold of \(q_{12}=0.9973\). The threshold is slightly lower under unequal planned trial sizes, with \(q_{12}\approx0.9969\) for both \((n_1,n_2)=(200,100)\) and \((200,400)\).

\section{Heterogeneous Treatment Effects}
\label{sec:hetero}
We next extend the framework to allow the trial-specific random treatment effect \(\Delta_j\) to vary around a common population-level treatment effect \(\Delta\).
For a given pair of trial-level PPE values \((q_1,q_2)\), under the heterogeneous setting, evidence mapping proceeds in two steps:
\[
(q_1,q_2)\longrightarrow q_{12}\longrightarrow q_S.
\]
First, \((q_1,q_2)\) is mapped through the endpoint-specific hierarchical (i.e., random-effect) model to the population-level PPE \(q_{12}\). Because the single-trial PPE \(q_S\) is defined with respect to the trial-specific effect \(\Delta_S\), the corresponding hierarchical model is then used to determine the value of \(q_S\) that implies the same population-level PPE \(q_{12}\). A single trial attaining this projected \(q_S\) is considered equivalent in evidentiary strength to the two-trial evidence represented by \((q_1,q_2)\). Thus, comparability between the two development paradigms is established at the population level, while the projected \(q_S\) translates this equivalence back to a common trial-level PPE scale.

For each endpoint type, mapping \((q_1,q_2)\) to \(q_{12}\) under heterogeneity requires the same endpoint-specific design information as for the corresponding mapping under homogeneity. Projecting \(q_{12}\) to \(q_S\) additionally requires the corresponding information for the single-trial design: arm-specific sample sizes and reference response probability for a binary endpoint, the sampling variance for a continuous endpoint, and arm-specific event counts for a time-to-event endpoint. These supplemental quantities are the planned single-trial counterparts of the inputs used in the first mapping step and are likewise routinely specified during trial design. The subsections below therefore focus on the hierarchical models and mapping steps introduced by heterogeneity, without restating these design-information requirements.

\subsection{Binary Endpoint}
For the binary endpoint, we consider an arm-based beta--binomial hierarchical model \citep{skellam1948probability,felsch2022betabinomial}
\[ X_{T_j}\mid p_{T_j} \sim \operatorname{Binomial}(n_{T_j},p_{T_j}), \qquad X_{C_j}\mid p_{C_j} \sim \operatorname{Binomial}(n_{C_j},p_{C_j}), \]
\[ p_{T_j}\mid p_T,\kappa \sim \operatorname{Beta}\{\kappa p_T,\kappa(1-p_T)\}, \qquad p_{C_j}\mid p_C,\kappa \sim \operatorname{Beta}\{\kappa p_C,\kappa(1-p_C)\}, \]
\[p_T,p_C\overset{\mathrm{ind}}{\sim}\operatorname{Beta}(a_0,b_0).\]

The trial-specific and population-level treatment effects are \[ \Delta_j=p_{T_j}-p_{C_j}, \qquad \Delta=p_T-p_C, \] respectively. The parameter \(\kappa\) controls the degree of between-trial heterogeneity, with smaller values corresponding to greater heterogeneity, whereas \(\kappa\to\infty\) recovers \(\Delta_1=\Delta_2=\Delta\) as trial-specific arm-level response probabilities converge to the common population-level response probabilities. We assume $\kappa$ is known (e.g., estimated from historical data), as is common in sample size determination for trial design.

For a given pair of trial-level PPE values \((q_1,q_2)\) under the two-trial paradigm,
the first mapping step determines the corresponding population-level PPE \(q_{12}(\kappa)\):

\[ q_{12}(\kappa) = \frac{ \displaystyle \int_{\delta}^{1} \pi_0(\Delta) L_{12}^{\mathrm{eff}} \left(\Delta;q_1,q_2,\kappa\right) \,d\Delta }{ \displaystyle \int_{-1}^{1} \pi_0(\Delta) L_{12}^{\mathrm{eff}} \left(\Delta;q_1,q_2,\kappa\right) \,d\Delta }, \]
where \(\pi_0(\Delta)\) denotes the prior density of the population-level treatment effect induced by the independent beta priors on \(p_T\) and \(p_C\), and \(L_{12}^{\mathrm{eff}}\left(\Delta;q_1,q_2,\kappa\right)\) denotes the reconstructed joint likelihood contribution corresponding to \((q_1,q_2)\) under the hierarchical model. The arm-specific sample sizes and the prespecified reference control-arm response probability \(p_C^{\mathrm{ref}}\) enter this reconstruction as in the homogeneous binary mapping but are suppressed for simplicity of notation. More details are provided in the \hyperlink{app-B1.2}{Appendix}.

Accordingly, we project \(q_{12}(\kappa)\) through the hierarchical model to obtain the corresponding single-trial PPE:

\[ q_S(\kappa) = \frac{ \displaystyle \int_{\delta}^{1} \pi_{\Delta,0}(\Delta_S;\kappa) L_{S,\Delta}^{\mathrm{eff}} \left(\Delta_S;q_{12}(\kappa),\kappa\right) \,d\Delta_S }{ \displaystyle \int_{-1}^{1} \pi_{\Delta,0}(\Delta_S;\kappa) L_{S,\Delta}^{\mathrm{eff}} \left(\Delta_S;q_{12}(\kappa),\kappa\right) \,d\Delta_S }, \]
where \(\pi_{\Delta,0}(\Delta_S;\kappa)\) denotes the marginal prior density of the trial-specific treatment effect induced by the hierarchical model. \(L_{S,\Delta}^{\mathrm{eff}}\left(\Delta_S;q_{12}(\kappa),\kappa\right)\) denotes the effective likelihood constructed so that the implied population-level PPE under the single-trial paradigm equals \(q_{12}(\kappa)\). Further algebraic details of the derivations are provided in the \hyperlink{app-B1.2}{Appendix}.

Thus, \(q_{12}(\kappa)\) summarizes the two-trial evidence for the population effect. At the prespecified reference control count, the projected \(q_S(\kappa)\) yields this same population-level PPE. For a completed single trial, evaluate the population-level PPE using its observed arm counts.
As \(\kappa\to\infty\), the trial-specific and population-level treatment effects coincide, and \(q_{12}(\kappa)\) and \(q_S(\kappa)\) accordingly converge to the same quantity, effectively recovering the homogeneous mapping in the limiting case of shared arm-level response probabilities across trials.

For numerical illustration, we retain the same settings as in the homogeneous binary setting. We set the total sample size under the single-trial paradigm to \(n_S=n_1+n_2\) and use the same \(1{:}1\) randomization ratio. We consider \(\kappa\in\{100,50,25\}\), corresponding to progressively greater between-trial heterogeneity. Figure~\ref{fig:binary-heterogeneous-project-surface} displays the resulting heterogeneous binary evidence mapping from \((q_1,q_2)\) to the trial-level PPE \(q_S(\kappa)\) under the single-trial paradigm, while Table~\ref{tab:binary-benchmark} reports the corresponding population-level \(q_{12}(\kappa)\) and trial-level \(q_S(\kappa)\) for selected \((q_1,q_2)\) benchmarks. As a representative example, consider aligned hypothetical two-trial program thresholds \(q_1=q_2=0.975\) with \(n_1=n_2=200\). The mapped population-level PPE \(q_{12}(\kappa)\) decreases from \(0.9749\) at \(\kappa=100\) to \(0.9439\) at \(\kappa=50\) and \(0.8874\) at \(\kappa=25\). The corresponding single-trial PPE thresholds \(q_S(\kappa)\) are \(0.9997\), \(0.9998\), and \(0.9999\), respectively. This example illustrates increasing heterogeneity lowers the mapped population-level PPE while increasing the required single-trial PPE.

\subsection{Continuous Endpoint}
Under the heterogeneous treatment-effect setting, we retain the summary-level normal likelihood for a continuous endpoint. For pivotal trial \(j\), let \(\Delta_j\) denote the trial-specific mean treatment difference and let \(\hat\Delta_j\) be the observed sample mean difference for trial $j$. We assume
\[
\hat\Delta_j\mid\Delta_j
\sim
\operatorname{N}(\Delta_j,s_j^2),
\qquad
\Delta_j\mid\Delta,\tau^2
\sim
\operatorname{N}(\Delta,\tau^2),
\qquad
\Delta\sim\operatorname{N}(m_0,\tau_0^2),
\]
where \(s_j^2\) is the known sampling variance of \(\hat\Delta_j\), \(\Delta\) is the population-level treatment effect, and \(\tau^2\) represents between-trial heterogeneity. Larger values of \(\tau^2\) correspond to greater heterogeneity, and \(\tau^2=0\) recovers the homogeneous setting. We assume that \(\tau^2\) is  known.

For a given pair of trial-level PPE values \((q_1,q_2)\) under the two-trial paradigm and a fixed \(\tau^2\), we first determine the corresponding population-level PPE
\[ q_{12}(\tau^2) = \Phi\left[ \sqrt{V_{12}} \left\{ \tau_0^{-2}(m_0-\delta) + \sum_{j=1}^{2} \frac{ \hat\Delta_j^{\mathrm{eff}}(q_j;s_j^2,\tau^2)-\delta }{ s_j^2+\tau^2 } \right\} \right], \]
where \(V_{12}=\left\{\tau_0^{-2}+\sum_{j=1}^{2}(s_j^2+\tau^2)^{-1}
\right\}^{-1}\), and \(\hat\Delta_j^{\mathrm{eff}}(q_j;s_j^2,\tau^2)\) denotes the effective treatment-effect summary introduced as an algebraic device to reconstruct the normal likelihood contribution corresponding to \(q_j\). It is calibrated under the induced marginal prior \(\Delta_j\sim\operatorname{N}(m_0,\tau_0^2+\tau^2)\), with more details provided in the \hyperlink{app-B2.2}{Appendix}.

Accordingly, we project \(q_{12}(\tau^2)\) through the same hierarchical model to obtain the corresponding trial-level PPE \(q_S(\tau^2)\) under the single-trial paradigm. Let \(s_S^2\) denote the sampling variance for the single trial. The corresponding trial-level PPE is
\[ q_S(\tau^2) = \Phi\left[ \sqrt{ \frac{ (\tau_0^2+\tau^2)(s_S^2+\tau^2) }{ \tau_0^2s_S^2 } } \,\Phi^{-1}\!\left\{q_{12}(\tau^2)\right\} + \frac{\tau^2(\delta-m_0)}{\tau_0^2} \sqrt{ \frac{ \tau_0^2+s_S^2+\tau^2 }{ s_S^2(\tau_0^2+\tau^2) } } \right]. \]  Intermediate algebra is provided in the \hyperlink{app-B2.2}{Appendix}.

For a fixed \(\tau^2\), a single-trial paradigm attaining \(q_S(\tau^2)\) is considered comparable in evidentiary strength to the two-trial paradigm evidence represented by \((q_1,q_2)\), because both correspond to the same population-level PPE \(q_{12}(\tau^2)\). As \(\tau^2\to0\), \(q_S(\tau^2)\) and \(q_{12}(\tau^2)\) coincide, recovering the homogeneous mapping.

For numerical illustration, we retain the homogeneous continuous endpoint setting and set the total sample size under the single-trial paradigm to \(n_S=n_1+n_2\) so that \(s_S^2=4/n_S\). We consider \(\tau\in\{0.10,0.20,0.50\}\), corresponding to progressively greater between-trial heterogeneity. Figure~\ref{fig:normal-heterogeneous-project-surface} displays the resulting heterogeneous continuous evidence mapping from \((q_1,q_2)\) to the trial-level PPE \(q_S(\tau^2)\) under the single-trial paradigm, while Table~\ref{tab:normal-benchmark} reports the corresponding population-level \(q_{12}(\tau^2)\) and trial-level \(q_S(\tau^2)\) across selected \((q_1,q_2)\) values. As a representative example, consider aligned hypothetical two-trial program thresholds \(q_1=q_2=0.975\) and planned sample sizes \(n_1=n_2=200\). The population-level PPE \(q_{12}(\tau^2)\) decreases from \(0.9882\) at \(\tau=0.10\) to \(0.9452\) at \(\tau=0.20\) and \(0.7747\) at \(\tau=0.50\). The corresponding trial-level PPE thresholds under the single-trial paradigm are \(0.9993\), \(0.9998\), and \(0.9999\), respectively.

\subsection{Time-to-Event Endpoint}
Under the heterogeneous treatment-effect setting, we retain the Weibull proportional-hazards model described previously and assume
\[
\Delta_j\mid\Delta,\tau^2
\sim
\operatorname{N}(\Delta,\tau^2),
\qquad
\Delta\sim
\operatorname{N}(m_0,\tau_0^2),
\]
where \(\Delta_j\) and \(\Delta\) denote the trial-specific and population-level treatment effects on the log-hazard-ratio scale, respectively, and \(\tau^2\) represents between-trial heterogeneity and is treated as fixed and known.

For a given pair of trial-level PPE values \((q_1,q_2)\) under the two-trial paradigm and a fixed \(\tau^2\), our objective is first to determine the corresponding population-level PPE
\[ q_{12}(\tau^2) = \frac{ \displaystyle \int_{-\infty}^{\delta} \phi(\Delta;m_0,\tau_0^2) \prod_{j=1}^{2} M_j^{\mathrm{eff}} \left( \Delta;q_j,d_{T_j},d_{C_j},\tau^2 \right) \,d\Delta }{ \displaystyle \int_{-\infty}^{\infty} \phi(\Delta;m_0,\tau_0^2) \prod_{j=1}^{2} M_j^{\mathrm{eff}} \left( \Delta;q_j,d_{T_j},d_{C_j},\tau^2 \right) \,d\Delta }, \]
where \[ M_j^{\mathrm{eff}} \left( \Delta;q_j,d_{T_j},d_{C_j},\tau^2 \right) = \int_{-\infty}^{\infty} \phi(\Delta_j;\Delta,\tau^2) e^{d_{T_j}\Delta_j} \left[ 1+e^{\Delta_j} r_j^{\mathrm{eff}} \left( q_j;d_{T_j},d_{C_j},\tau^2 \right) \right]^{-(a_\lambda+d_j)} \,d\Delta_j. \]
Here, \(r_j^{\mathrm{eff}}\left(q_j;d_{T_j},d_{C_j},\tau^2\right)\) serves as the same algebraic device as in the homogeneous setting. Under the hierarchical model, it is obtained with the induced marginal prior \(\Delta_j\sim\operatorname{N}(m_0,\tau_0^2+\tau^2)\), with further details provided in the \hyperlink{app-B3.2}{Appendix}.

Accordingly, we project \(q_{12}(\tau^2)\) through the same hierarchical model to obtain the corresponding trial-level PPE \(q_S(\tau^2)\) under the single-trial paradigm. Let \(d_{T_S}\) and \(d_{C_S}\) denote the arm-specific event counts with \(d_S=d_{T_S}+d_{C_S}\). The corresponding trial-level PPE is
\[ q_S(\tau^2) = \frac{ \displaystyle \int_{-\infty}^{\delta} \phi(\Delta_S;m_0,\tau_0^2+\tau^2) e^{d_{T_S}\Delta_S} \left[ 1+e^{\Delta_S} r_S^{\mathrm{eff}} \left( q_{12}(\tau^2); d_{T_S},d_{C_S},\tau^2 \right) \right]^{-(a_\lambda+d_S)} \,d\Delta_S }{ \displaystyle \int_{-\infty}^{\infty} \phi(\Delta_S;m_0,\tau_0^2+\tau^2) e^{d_{T_S}\Delta_S} \left[ 1+e^{\Delta_S} r_S^{\mathrm{eff}} \left( q_{12}(\tau^2); d_{T_S},d_{C_S},\tau^2 \right) \right]^{-(a_\lambda+d_S)} \,d\Delta_S }. \]
Here, \(r_S^{\mathrm{eff}} \left(q_{12}(\tau^2);d_{T_S},d_{C_S},\tau^2\right)\) serves as a similar algebraic device constructed so that the corresponding population-level PPE under the single-trial paradigm equals \(q_{12}(\tau^2)\). More details are provided in the \hyperlink{app-B3.2}{Appendix}.

For a fixed \(\tau^2\), a single trial attaining the mapped \(q_S(\tau^2)\) is considered comparable in evidentiary strength to the two-trial evidence represented by \((q_1,q_2)\), because both correspond to the same population-level PPE \(q_{12}(\tau^2)\). As \(\tau^2\to0\), \(q_S(\tau^2)\) and \(q_{12}(\tau^2)\) coincide, recovering the homogeneous mapping.

For numerical illustration, we retain the homogeneous time-to-event settings and set the total sample size under the single-trial paradigm to \(n_S=n_1+n_2\) and assume the same \(1{:}1\) randomization ratio and no censoring. We consider \(\tau\in\{0.10,0.20,0.50\}\), corresponding to progressively greater between-trial heterogeneity on the log-hazard-ratio scale. Figure~\ref{fig:weibull-heterogeneous-project-surface} displays the resulting heterogeneous time-to-event evidence mapping from \((q_1,q_2)\) to the trial-level PPE \(q_S(\tau^2)\) under the single-trial paradigm, while Table~\ref{tab:weibull-benchmark} reports the corresponding population-level \(q_{12}(\tau^2)\) and trial-level \(q_S(\tau^2)\) across selected \((q_1,q_2)\) benchmarks. As a representative example, consider aligned hypothetical two-trial thresholds \(q_1=q_2=0.975\) and planned sample sizes \(n_1=n_2=200\). The mapped population-level PPE \(q_{12}(\tau^2)\) is \(0.9883\), \(0.9454\), and \(0.7721\) for \(\tau=0.10\), \(0.20\), and \(0.50\), respectively. The corresponding single-trial PPE thresholds \(q_S(\tau^2)\) are \(0.9993\), \(0.9998\), and \(>0.9999\), respectively.

\section{Discussion}
This work provides a Bayesian framework for evaluating evidentiary strength of effectiveness between the single-trial and two-trial paradigms on the PPE scale, a common and directly interpretable measure of evidentiary strength aligned with the Bayesian quantities discussed in FDA's 2026 Bayesian draft guidance \citep{fda2026bayesian}. One potential application is to support the planning of a pivotal trial under the single-trial paradigm in a therapeutic area where prior approvals have predominantly relied on two pivotal trials. In this setting, the framework can help contextualize a proposed single-trial PPE threshold by comparing it with the evidentiary strength implied by prespecified trial-level thresholds under a conventional two-trial strategy. Such comparisons may provide complementary quantitative support for discussions with regulators and other stakeholders during trial planning. Although our approach requires estimates of summary statistics (e.g., the reference control response rate, or the mean and standard deviation for a continuous outcome), these quantities are routinely assumed and used in sample size calculations. Thus, the framework generally does not require additional strong assumptions. For retrospective review, the same framework can support comparisons of observed evidentiary strength across development paradigms under aligned estimands and modeling assumptions.

Although the proposed framework focuses on PPE, a natural question is how it relates to existing methods for combining trial-level \(p\)-values. The distinction lies primarily in the inferential objective. Our framework compares the strength of evidence through posterior probabilities that a specified treatment-effect estimand satisfies an efficacy criterion. In contrast, methods such as Fisher's \citep{fisher1932} and Stouffer's \citep{stouffer1949} combine trial-level \(p\)-values into a statistic calibrated against its null distribution, providing a basis for frequentist error control. Although both approaches summarize evidence, matching posterior evidentiary strength and matching frequentist operating characteristics are distinct objectives. Equivalence under one criterion therefore does not imply equivalence under the other.

Several considerations are important when applying the proposed evidence-mapping framework. First, the heterogeneous-effect setting treats the heterogeneity parameter as fixed and known for modeling simplicity and to make its influence on the evidence mapping transparent. In practice, the degree of between-trial heterogeneity is generally unknown and can be difficult to estimate with a limited number of pivotal trials. A natural extension is to place a prior on the heterogeneity parameter and integrate over its posterior uncertainty in the evidence mapping. Alternatively, sensitivity analyses over a clinically plausible range can assess the dependence of the mapping on the assumed degree of heterogeneity.

Second, our investigation focuses specifically on the primary endpoint within the clinical-trial component of an evidentiary package. The 2026 revised draft guidance recognizes that confirmatory evidence may also arise from a broader range of sources,  including earlier-phase clinical studies, evidence from related indications or populations, mechanistic or pharmacodynamic evidence, animal models, natural history data, and real-world data \citep{fda2023confirmatory,fda2026substantial}. Nonetheless, the proposed methodology directly supports prospective trial planning by mapping prespecified two-trial PPE benchmarks onto equivalent single-trial evidentiary criteria, while also facilitating retrospective evaluations under harmonized estimands and modeling assumptions. By formalizing this mapping, our framework provides a principled, quantitative tool to determine when a single pivotal study delivers evidentiary strength commensurate with the conventional two-trial standard.

\begin{singlespace}
\pdfbookmark[1]{Acknowledgments}{acknowledgments}
\section*{Acknowledgments}
The authors used OpenAI's ChatGPT (GPT-6.3 Astra) to assist with language editing. The authors directed the use of this tool, reviewed and verified the AI-assisted content, and take full responsibility for the accuracy and integrity of the work.

\medskip
\section*{Conflict of interest.} None declared.
\end{singlespace}

\clearpage

\begin{figure}[p]
\pdfbookmark[1]{Figures}{figures}
\centering
\raisebox{-\height}{\includegraphics[width=0.975\linewidth,trim=0 39bp 0 28bp,clip]{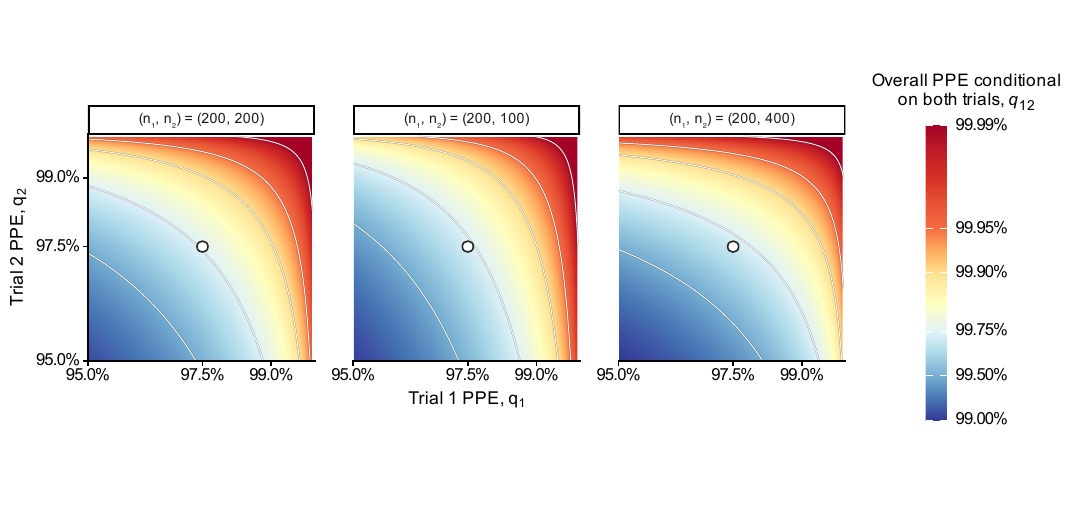}}%
\makebox[0pt][r]{\makebox[0.975\linewidth][l]{\raisebox{-16pt}{\textbf{(a)}}}}\par
\vspace{6pt}
\raisebox{-\height}{\includegraphics[width=0.975\linewidth,trim=0 90bp 0 87bp,clip]{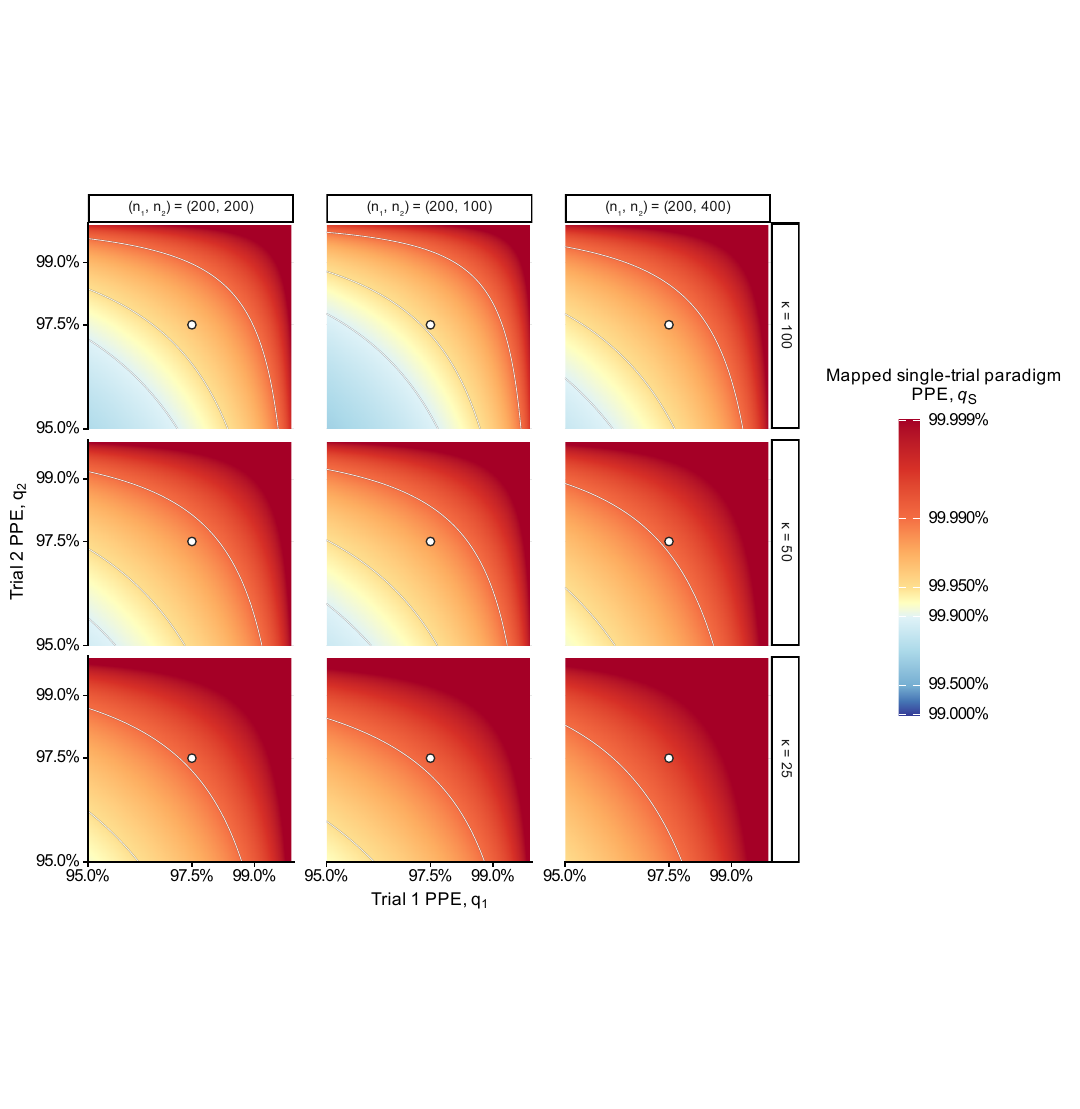}}%
\makebox[0pt][r]{\makebox[0.975\linewidth][l]{\raisebox{-16pt}{\textbf{(b)}}}}\par
\caption{\textbf{Evidentiary strength mapping for the binary endpoint.} \textbf{(a)}
Posterior probability of effectiveness (PPE) \(q_{12}\) corresponding to a given pair \((q_1,q_2)\) under the homogeneous setting. Columns represent the sample-size configurations \((n_1,n_2)=(200,200),(200,100),(200,400)\). A reference control-arm response probability of 0.3 is used for calculation. \textbf{(b)} Under heterogeneous treatment effects, the given pair \((q_1,q_2)\) is first mapped to the population-level PPE \(q_{12}(\kappa)\) and then to the corresponding trial-level PPE \(q_S(\kappa)\) under the single-trial paradigm with sample size \(n_S=n_1+n_2\). Rows represent increasing levels of between-trial heterogeneity, and columns represent the same sample-size configurations. The white point marks \(q_1=q_2=0.975\).}
\label{fig:binary-project-surface}
\panelref{fig:binary-equivalence-curves}{a}
\panelref{fig:binary-heterogeneous-project-surface}{b}
\end{figure}

\begin{figure}[p]
\centering
\raisebox{-\height}{\includegraphics[width=0.975\linewidth,trim=0 39bp 0 28bp,clip]{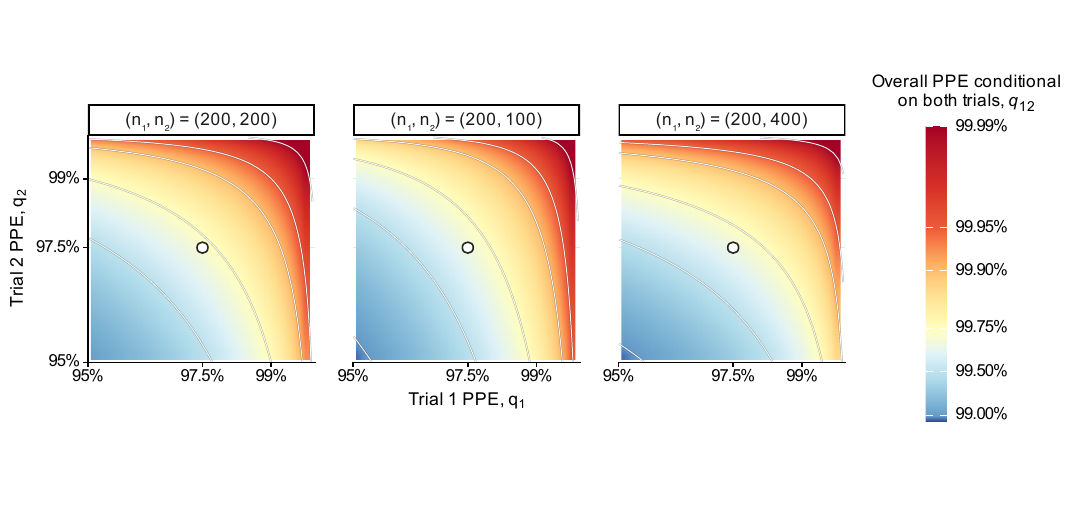}}%
\makebox[0pt][r]{\makebox[0.975\linewidth][l]{\raisebox{-16pt}{\textbf{(a)}}}}\par
\vspace{6pt}
\raisebox{-\height}{\includegraphics[width=0.975\linewidth,trim=0 90bp 0 87bp,clip]{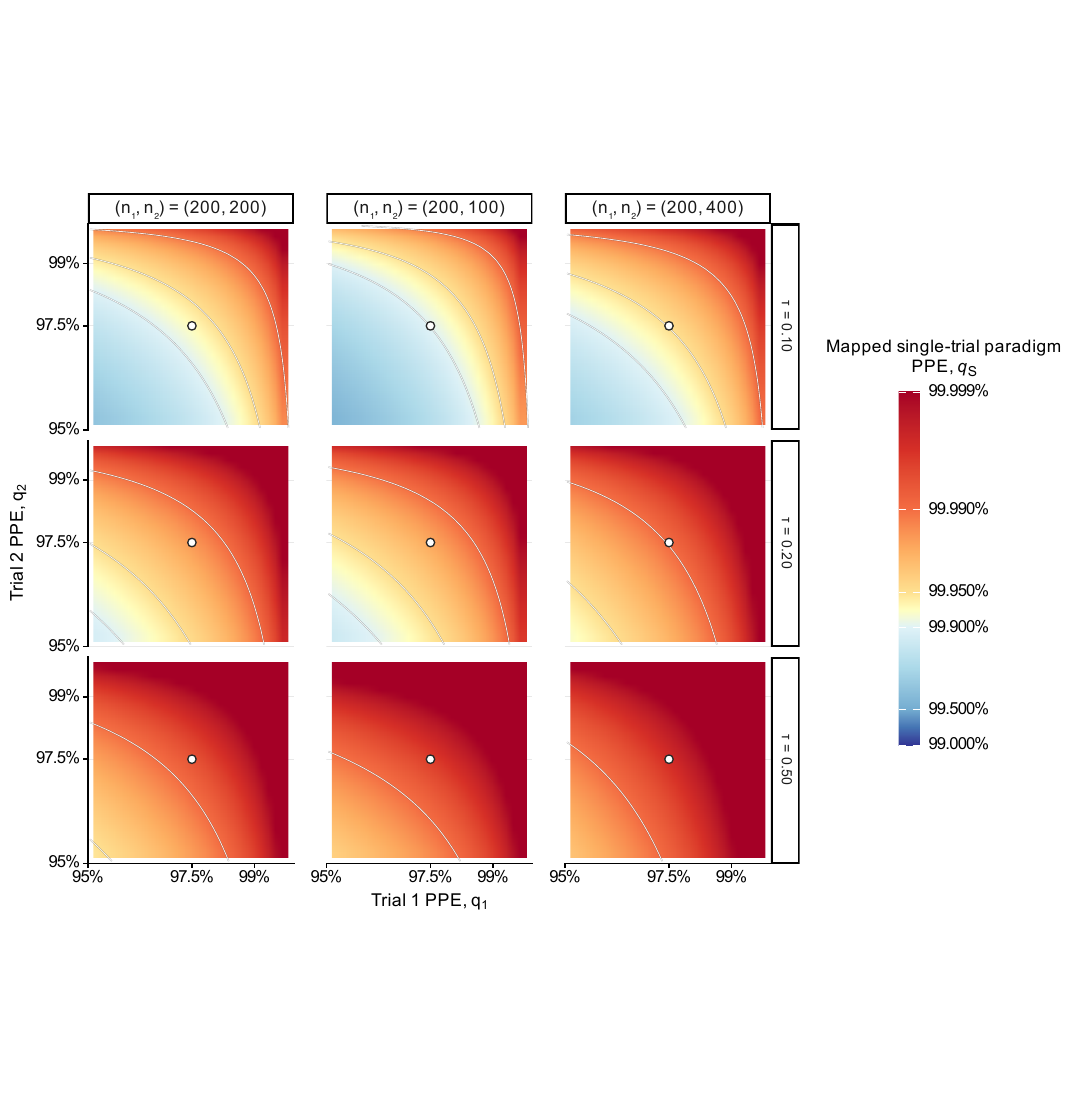}}%
\makebox[0pt][r]{\makebox[0.975\linewidth][l]{\raisebox{-16pt}{\textbf{(b)}}}}\par
\caption{\textbf{Evidentiary strength mapping for the continuous endpoint.}
\textbf{(a)} Posterior probability of effectiveness (PPE) \(q_{12}\) corresponding to a given pair \((q_1,q_2)\) under the homogeneous normal model. Columns represent the sample-size configurations \((n_1,n_2)=(200,200),(200,100),(200,400)\), with \(s_j^2=4/n_j\) under \(1{:}1\) randomization.
\textbf{(b)} Under heterogeneous treatment effects, the given pair
\((q_1,q_2)\) is first mapped to the population-level PPE \(q_{12}(\tau^2)\) and then to the corresponding trial-level PPE \(q_S(\tau^2)\) under the single-trial paradigm with sample size \(n_S=n_1+n_2\). Rows represent increasing levels of between-trial heterogeneity, and columns represent the same sample-size configurations. The white point marks \(q_1=q_2=0.975\).}
\label{fig:normal-homogeneous}
\panelref{fig:normal-equivalence-curves}{a}
\panelref{fig:normal-heterogeneous-project-surface}{b}
\end{figure}

\begin{figure}[p]
\centering
\raisebox{-\height}{\includegraphics[width=0.975\linewidth,trim=0 39bp 0 28bp,clip]{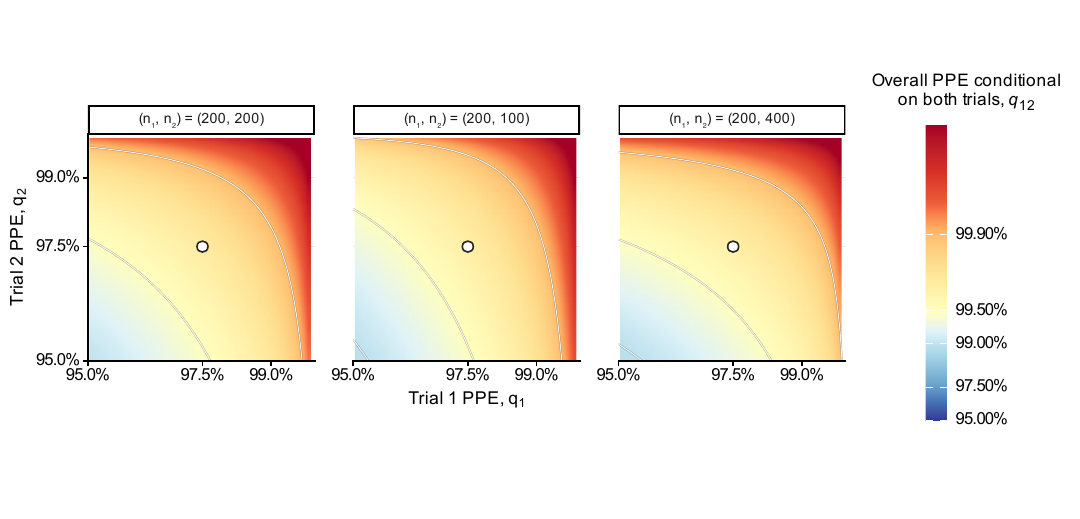}}%
\makebox[0pt][r]{\makebox[0.975\linewidth][l]{\raisebox{-16pt}{\textbf{(a)}}}}\par
\vspace{6pt}
\raisebox{-\height}{\includegraphics[width=0.975\linewidth,trim=0 90bp 0 87bp,clip]{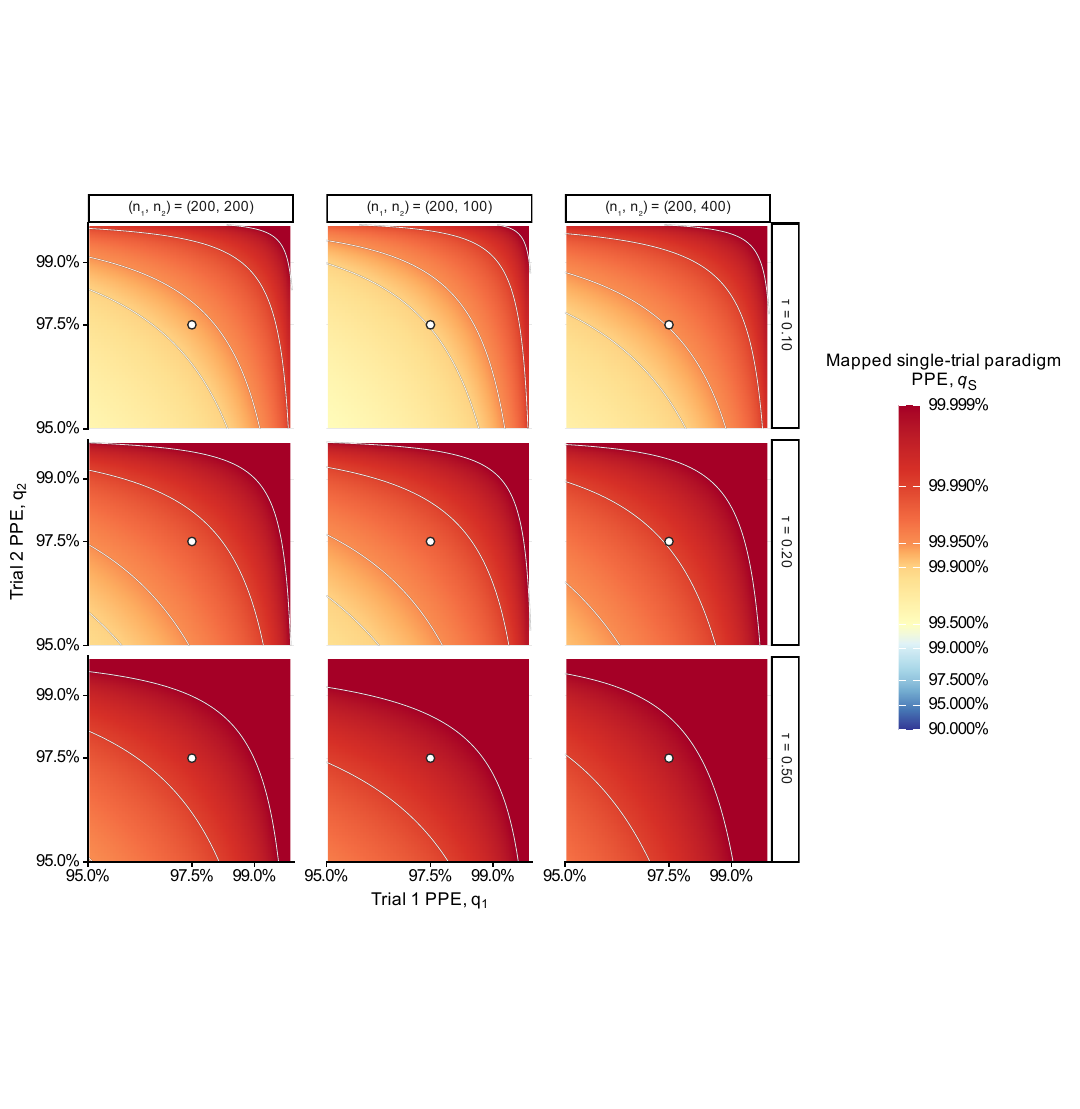}}%
\makebox[0pt][r]{\makebox[0.975\linewidth][l]{\raisebox{-16pt}{\textbf{(b)}}}}\par
\caption{\textbf{Evidentiary strength mapping for the time-to-event endpoint.}
\textbf{(a)} Posterior probability of effectiveness (PPE) \(q_{12}\) corresponding to a given pair \((q_1,q_2)\) under the homogeneous Weibull model. Columns represent the sample-size configurations \((n_1,n_2)=(200,200),(200,100),(200,400)\) with no censoring.
\textbf{(b)} Under heterogeneous treatment effects, the given pair \((q_1,q_2)\) is first mapped to the population-level PPE \(q_{12}(\tau^2)\) and then to the corresponding trial-level PPE \(q_S(\tau^2)\) under the single-trial paradigm with sample size \(n_S=n_1+n_2\). Rows represent increasing levels of between-trial heterogeneity, and columns represent the same sample-size configurations. The white point marks \(q_1=q_2=0.975\).}
\label{fig:weibull-homogeneous}
\panelref{fig:weibull-equivalence-curves}{a}
\panelref{fig:weibull-heterogeneous-project-surface}{b}
\end{figure}

\clearpage
\begin{table}[!htbp]
\pdfbookmark[1]{Tables}{tables}
\centering
\scriptsize
\setlength{\tabcolsep}{17.9pt}

\caption{Evidentiary strength mapping for the binary endpoint across selected two-trial paradigm thresholds under homogeneous and heterogeneous treatment-effect settings.}
\vspace{0.4em}
\label{tab:binary-benchmark}

\begin{tabular}{@{}llcccccc@{}}
\toprule
& &
\multicolumn{2}{c}{\(q_1=q_2=90\%\)} &
\multicolumn{2}{c}{\(q_1=q_2=95\%\)} &
\multicolumn{2}{c}{\(q_1=q_2=97.5\%\)} \\
\cmidrule(lr){3-4}
\cmidrule(lr){5-6}
\cmidrule(lr){7-8}

\((n_1,n_2)\) & \(\kappa\) &
\(q_{12}\) & \(q_S\) &
\(q_{12}\) & \(q_S\) &
\(q_{12}\) & \(q_S\) \\
\midrule

\((200,200)\) & \textemdash & 96.77\% & 96.77\% & 99.11\% & 99.11\% & 99.76\% & 99.76\% \\
& \(100\) & 89.96\% & 98.72\% & 94.97\% & 99.79\% & 97.49\% & 99.97\% \\
& \(50\) & 85.02\% & 99.09\% & 90.86\% & 99.88\% & 94.39\% & 99.98\% \\
& \(25\) & 78.59\% & 99.32\% & 84.55\% & 99.92\% & 88.74\% & 99.99\% \\

\addlinespace

\((200,100)\) & \textemdash & 96.62\% & 96.62\% & 99.04\% & 99.04\% & 99.73\% & 99.73\% \\
& \(100\) & 91.39\% & 98.52\% & 96.01\% & 99.74\% & 98.16\% & 99.96\% \\
& \(50\) & 87.42\% & 99.01\% & 92.95\% & 99.86\% & 96.04\% & 99.98\% \\
& \(25\) & 81.71\% & 99.35\% & 87.73\% & 99.93\% & 91.70\% & 99.99\% \\

\addlinespace

\((200,400)\) & \textemdash & 96.52\% & 96.52\% & 98.99\% & 98.99\% & 99.72\% & 99.72\% \\
& \(100\) & 87.49\% & 98.98\% & 93.00\% & 99.85\% & 96.07\% & 99.98\% \\
& \(50\) & 81.95\% & 99.31\% & 87.96\% & 99.92\% & 91.90\% & 99.99\% \\
& \(25\) & 75.41\% & 99.50\% & 81.13\% & 99.95\% & 85.37\% & \(>99.99\%\) \\

\bottomrule
\end{tabular}

\begin{minipage}{0.98\linewidth}
\footnotesize
{\textit{Note:} Dependence of \(q_{12}\) and \(q_S\) on \(\kappa\) is omitted from the column headings for brevity. A dash in the \(\kappa\) column denotes the homogeneous model in Section~3.1, which assumes a common risk difference and allows control-arm response probabilities to vary across trials. The values \(\kappa=100,50,\) and \(25\) represent progressively greater between-trial heterogeneity. Under homogeneity, the population-level and trial-specific treatment effects coincide, so \(q_S=q_{12}\). Under heterogeneity, \(q_{12}\) is the mapped population-level PPE corresponding to \((q_1,q_2)\). The corresponding single-trial PPE threshold \(q_S\) is obtained by matching \(q_{12}\) under the same hierarchical model, with the single-trial sample size set to \(n_S=n_1+n_2\).}
\end{minipage}

\end{table}

\begin{table}[!htbp]
\centering
\scriptsize
\setlength{\tabcolsep}{17.9pt}

\caption{Evidentiary strength mapping for the continuous endpoint across selected two-trial paradigm thresholds under homogeneous and heterogeneous treatment-effect settings.}
\vspace{0.4em}
\label{tab:normal-benchmark}

\begin{tabular}{@{}llcccccc@{}}
\toprule
& &
\multicolumn{2}{c}{\(q_1=q_2=90\%\)} &
\multicolumn{2}{c}{\(q_1=q_2=95\%\)} &
\multicolumn{2}{c}{\(q_1=q_2=97.5\%\)} \\
\cmidrule(lr){3-4}
\cmidrule(lr){5-6}
\cmidrule(lr){7-8}

\((n_1,n_2)\) & \(\tau\) &
\(q_{12}\) & \(q_S\) &
\(q_{12}\) & \(q_S\) &
\(q_{12}\) & \(q_S\) \\
\midrule

\((200,200)\) & \(0\)    & 96.50\% & 96.50\% & 99.00\% & 99.00\% & 99.72\% & 99.72\% \\
& \(0.10\) & 93.05\% & 98.18\% & 97.12\% & 99.64\% & 98.82\% & 99.93\% \\
& \(0.20\) & 85.23\% & 99.04\% & 91.04\% & 99.87\% & 94.52\% & 99.98\% \\
& \(0.50\) & 68.91\% & 99.41\% & 73.67\% & 99.94\% & 77.47\% & 99.99\% \\

\addlinespace

\((200,100)\) & \(0\)    & 96.30\% & 96.30\% & 98.91\% & 98.91\% & 99.69\% & 99.69\% \\
& \(0.10\) & 93.69\% & 97.85\% & 97.52\% & 99.53\% & 99.03\% & 99.90\% \\
& \(0.20\) & 87.55\% & 98.94\% & 93.05\% & 99.85\% & 96.10\% & 99.98\% \\
& \(0.50\) & 71.95\% & 99.51\% & 77.23\% & 99.95\% & 81.31\% & \(>99.99\%\) \\

\addlinespace

\((200,400)\) & \(0\)    & 96.30\% & 96.30\% & 98.91\% & 98.91\% & 99.69\% & 99.69\% \\
& \(0.10\) & 91.37\% & 98.45\% & 96.00\% & 99.72\% & 98.15\% & 99.95\% \\
& \(0.20\) & 82.18\% & 99.27\% & 88.17\% & 99.91\% & 92.08\% & 99.99\% \\
& \(0.50\) & 66.41\% & 99.57\% & 70.67\% & 99.96\% & 74.15\% & \(>99.99\%\) \\

\bottomrule
\end{tabular}

\begin{minipage}{0.98\linewidth}
\footnotesize
{\textit{Note:} Dependence of \(q_{12}\) and \(q_S\) on \(\tau^2\) is omitted from the column headings for brevity. The limit \(\tau=0\) corresponds to the homogeneous setting, whereas \(\tau=0.10,0.20,\) and \(0.50\) represent progressively greater between-trial heterogeneity. Under homogeneity, the population-level and trial-specific treatment effects coincide, so \(q_S=q_{12}\). Under heterogeneity, \(q_{12}\) is the mapped population-level PPE corresponding to \((q_1,q_2)\). The corresponding single-trial PPE threshold \(q_S\) is obtained by matching \(q_{12}\) under the same hierarchical model, with the single-trial sample size set to \(n_S=n_1+n_2\).
}

\end{minipage}

\end{table}
\begin{table}[!htbp]
\centering
\scriptsize
\setlength{\tabcolsep}{17.9pt}

\caption{Evidentiary strength mapping for the time-to-event endpoint across selected two-trial paradigm thresholds under homogeneous and heterogeneous treatment-effect settings.}
\vspace{0.4em}
\label{tab:weibull-benchmark}

\begin{tabular}{@{}llcccccc@{}}
\toprule
& &
\multicolumn{2}{c}{\(q_1=q_2=90\%\)} &
\multicolumn{2}{c}{\(q_1=q_2=95\%\)} &
\multicolumn{2}{c}{\(q_1=q_2=97.5\%\)} \\
\cmidrule(lr){3-4}
\cmidrule(lr){5-6}
\cmidrule(lr){7-8}

\((n_1,n_2)\) & \(\tau\) &
\(q_{12}\) & \(q_S\) &
\(q_{12}\) & \(q_S\) &
\(q_{12}\) & \(q_S\) \\
\midrule

\((200,200)\) & \(0\)   & 96.53\% & 96.53\% & 99.01\% & 99.01\% & 99.73\% & 99.73\% \\
& \(0.10\) & 93.08\% & 98.20\% & 97.15\% & 99.64\% & 98.83\% & 99.93\% \\
& \(0.20\) & 85.23\% & 99.06\% & 91.05\% & 99.87\% & 94.54\% & 99.98\% \\
& \(0.50\) & 68.69\% & 99.47\% & 73.42\% & 99.95\% & 77.21\% & \(>99.99\%\) \\

\addlinespace

\((200,100)\) & \(0\)   & 96.34\% & 96.34\% & 98.92\% & 98.92\% & 99.69\% & 99.69\% \\
& \(0.10\) & 93.74\% & 97.87\% & 97.55\% & 99.54\% & 99.05\% & 99.90\% \\
& \(0.20\) & 87.57\% & 98.97\% & 93.08\% & 99.85\% & 96.14\% & 99.98\% \\
& \(0.50\) & 71.74\% & 99.57\% & 77.00\% & 99.96\% & 81.08\% & \(>99.99\%\) \\

\addlinespace

\((200,400)\) & \(0\)   & 96.32\% & 96.32\% & 98.92\% & 98.92\% & 99.69\% & 99.69\% \\
& \(0.10\) & 91.39\% & 98.46\% & 96.02\% & 99.72\% & 98.16\% & 99.95\% \\
& \(0.20\) & 82.17\% & 99.28\% & 88.17\% & 99.92\% & 92.08\% & 99.99\% \\
& \(0.50\) & 66.21\% & 99.62\% & 70.43\% & 99.97\% & 73.89\% & \(>99.99\%\) \\

\bottomrule
\end{tabular}

\begin{minipage}{0.98\linewidth}
\footnotesize
{\textit{Note:} Dependence of \(q_{12}\) and \(q_S\) on \(\tau^2\) is omitted from the column headings for brevity. The limit \(\tau=0\) corresponds to the homogeneous setting, whereas \(\tau=0.10,0.20,\) and \(0.50\) represent progressively greater between-trial heterogeneity. Under homogeneity, the population-level and trial-specific treatment effects coincide, so \(q_S=q_{12}\). Under heterogeneity, \(q_{12}\) is the mapped population-level PPE corresponding to \((q_1,q_2)\). The corresponding single-trial PPE threshold \(q_S\) is obtained by matching \(q_{12}\) under the same hierarchical model, with the single-trial sample size set to \(n_S=n_1+n_2\).}

\end{minipage}

\end{table}

\clearpage
\pdfbookmark[1]{References}{references}
\bibliography{Reference}

\clearpage
\singlespacing
\setcounter{equation}{0}
\renewcommand{\theequation}{B.\arabic{equation}}
\renewcommand{\theHequation}{appendix.B.\arabic{equation}}
\pdfbookmark[1]{Appendix A}{app-A}
\section*{Appendix A}
\pdfbookmark[2]{A.1 Proof of Proposition 1}{app-A1}
\subsection*{A.1 Proof of Proposition 1}
\label{app:proposition}

\noindent\textit{Proof.}
It suffices to give a counterexample under a fixed prior and efficacy criterion. Write \(\phi(\cdot;m,v)\) for the normal density with mean \(m\) and variance \(v\), and \(\Phi\) for the standard normal distribution function. Let \(\Delta\sim\operatorname{N}(0,1)\), set \(\delta=0\), and define the posterior probability of effectiveness (PPE) functional
\[
\mathcal Q(L)=
\frac{\int_0^\infty \phi(\Delta;0,1)L(\Delta)\,d\Delta}
{\int_{-\infty}^\infty \phi(\Delta;0,1)L(\Delta)\,d\Delta}.
\]
For the normal likelihood
\[
L(\Delta;y,s^2)\propto
\exp\left\{-\frac{(y-\Delta)^2}{2s^2}\right\},
\]
where \(s>0\), normal conjugacy gives posterior mean \(y/(1+s^2)\) and variance \(s^2/(1+s^2)\). Consequently,
\[
\mathcal Q\{L(\Delta;y,s^2)\}
=\Phi\left\{\frac{y}{s\sqrt{1+s^2}}\right\}.
\]
Consider the likelihood contributions from independent trials,
\[
L_1=L(\Delta;\sqrt{2},1),\qquad
\widetilde L_1=L(\Delta;2\sqrt{5},4),\qquad
L_2=L(\Delta;0,1).
\]
Then \(\mathcal Q(L_1)=\mathcal Q(\widetilde L_1)=\Phi(1)\) and \(\mathcal Q(L_2)=1/2\), whereas
\[
\mathcal Q(L_1L_2)
=\Phi\left(\sqrt{\frac{2}{3}}\right)
\ne\Phi\left(\frac{\sqrt{5}}{3}\right)
=\mathcal Q(\widetilde L_1L_2).
\]
Thus, the same pair \((q_1,q_2)\) can correspond to different overall PPEs \(q_{12}\), even with the prior and efficacy criterion held fixed. \hfill\(\square\)

\pdfbookmark[2]{A.2 Properties of the evidence mapping}{app-A2}
\subsection*{A.2 Properties of the evidence mapping}
\label{app:proposition2}

\noindent Fix the model, prior distributions, efficacy margin \(\delta\), and design inputs in Sections~3 and~4. For \(j\in\{1,2,S\}\), write \(u_j\) for the summary that varies in the calibration and \(F_j(u_j)\) for the corresponding trial-level PPE. Write \(H(u_1,u_2)\) for the population-level PPE based on both reference trials and \(G_S(u_S)\) for the population-level PPE based on the planned single trial. Under homogeneity, \(G_S=F_S\).

\begin{center}
\small
\begin{tabular}{@{}lll@{}}
\hline
Endpoint & Summary \(u_j\) & Fixed inputs \\
\hline
Binary & \(x_{T_j}\in[0,n_{T_j}]\) & \(n_{T_j},n_{C_j},\ x_{C_j}=n_{C_j}p_C^{\mathrm{ref}}\) \\
Continuous & \(\widehat\Delta_j\in\mathbb R\) & Sampling variance \(s_j^2\) \\
Time to event & \(r_j\in(0,\infty)\) & \(d_{T_j},d_{C_j}\) and Weibull shape \(\nu\) \\
\hline
\end{tabular}
\end{center}

\noindent For binary endpoints, assume the uniform priors in \hyperlink{app-B1.2}{Appendix~B.1} on trial arm probabilities under homogeneity and on population arm probabilities under heterogeneity, \(0<p_C^{\mathrm{ref}}<1\), \(-1<\delta<1\), and positive arm sizes. Fractional counts are allowed in prospective calibration. For the other endpoints, assume a finite margin. Where applicable, assume positive sampling and prior variances, \(a_\lambda,b_\lambda,\nu,\kappa>0\), and fixed \(\tau^2\geq0\).

\medskip
\noindent\textbf{Proposition 2 (Conditional identification and monotonicity).} Under both homogeneous and heterogeneous treatment-effect settings, with the design inputs and, where applicable, the heterogeneity parameter held fixed, \(F_j\), \(G_S\), and \(H\) are continuous and strictly increasing in each of their arguments. Hence, for \(q_j\in\operatorname{range}(F_j)\), \(j=1,2\), the overall PPE
\[
q_{12}=M(q_1,q_2)=H\!\left(F_1^{-1}(q_1),F_2^{-1}(q_2)\right)
\]
is uniquely determined and strictly increasing in each trial-level PPE. An exact match exists if and only if \(q_{12}\in\operatorname{range}(G_S)\). In that case the unique matching single-trial PPE is
\[
q_S=F_S\!\left(G_S^{-1}(q_{12})\right).
\]

\noindent\textbf{Corollary.} If both prespecified thresholds are attainable, the smallest population-level PPE consistent with success in both trials is achieved when each trial just meets its threshold,
\[
q_{12}^*=M(q_1^*,q_2^*)=
\min_{\substack{q_j\in\operatorname{range}(F_j),\ q_j\geq q_j^*\\ j=1,2}} M(q_1,q_2).
\]
For integer binary counts with fixed control counts, replace each cutoff by the smallest attainable PPE at or above it, if such a value exists.

\medskip
\noindent\textit{Proof.} Suppose a density is multiplied by \(R>0\) and renormalized. The change in the expectation of \(g(X)\) is \(\operatorname{Cov}\{g(X),R(X)\}/E\{R(X)\}\), assuming the expectations exist. For independent copies \(X,X'\), twice the covariance equals
\[
E\!\left[(g(X)-g(X'))(R(X)-R(X'))\right].
\]
This is positive if \(R\) is strictly increasing and \(g\) is nondecreasing and not almost surely constant. The same conclusion holds if both monotonicities are reversed.

\paragraph{Binary endpoint under homogeneous treatment effects.}
Use the notation of \hyperlink{app-B1.2}{Appendix~B.1} and suppress the trial index. Let \(x=x_T\), \(c=x_C\), \(t=\Delta\), and \(v=p_T\). Extend \(C(w)=B(w;c,n_C)\) by zero outside \((0,1)\). For \(x'>x\), the common conditional prior factor \(1/(1-|t|)\) cancels, giving
\[
\frac{L(t;x',c)}{L(t;x,c)}
=E_{t,x}\!\left[\left(\frac{V}{1-V}\right)^{x'-x}\right],
\qquad f_{t,x}(v)\propto B(v;x,n_T)C(v-t),\quad 0<v<1.
\]
Since \(0<c<n_C\), \(\log C\) is strictly concave on \((0,1)\). For \(t'>t\), the ratio \(C(v-t')/C(v-t)\) therefore increases strictly on the overlap of the supports. Both endpoints of \((\max(0,t),\min(1,1+t))\) are nondecreasing in \(t\). Thus \(f_{t',x}-f_{t,x}\) changes sign only from negative to positive, including when the supports are disjoint. The expectation of the strictly increasing function in the display increases strictly with \(t\). The likelihood ratio is unchanged by multiplication by the other trial's fixed likelihood. Applying the covariance argument with \(g(t)=\mathbf 1\{t>\delta\}\) proves the assertion for one or both trials.

\paragraph{Binary endpoint under heterogeneous treatment effects.}
Increasing \(x\) to \(x'\) multiplies the posterior density of the trial-specific treatment probability \(v\) by a factor proportional to \(R(v)=\{v/(1-v)\}^{x'-x}\). For the population treatment probability \(p\), \hyperlink{app-B1.2}{Appendix~B.1} gives
\[
\frac{H_\kappa(p;x',n_T)}{H_\kappa(p;x,n_T)}
= E\{R(V)\},\qquad
V\sim\operatorname{Beta}\{\kappa p+x,\kappa(1-p)+n_T-x\}.
\]
Raising \(p\) to \(p'>p\) reweights this beta density by a factor proportional to \(\{v/(1-v)\}^{\kappa(p'-p)}\). Hence the expectation increases strictly in \(p\). At either level the independent control posterior remains unchanged. Its distribution function evaluated at the treatment probability minus \(\delta\) is nondecreasing and nonconstant. The covariance argument proves strict increase at both levels. The other trial's fixed contribution cancels from the population treatment likelihood ratio.

\paragraph{Continuous endpoint under homogeneous and heterogeneous treatment effects.}
By \hyperlink{app-B2.2}{Appendix~B.2}, the trial-level and population-level posterior means are affine in the relevant summaries with strictly positive coefficients. The posterior variances are fixed. Thus the normal upper-tail probabilities increase strictly in each summary, including when \(\tau=0\).

\paragraph{\spaceskip=0.29em plus 0.10em minus 0.10em\relax Time-to-event endpoint under homogeneous and heterogeneous treatment effects.}
For \(r'>r\), the ratio of the kernels in \hyperlink{app-B3.2}{Appendix~B.3} is
\[
R(t)=\frac{K_j(t;r')}{K_j(t;r)}
=\left(\frac{1+r e^t}{1+r'e^t}\right)^{a_\lambda+d_j}.
\]
It decreases strictly with \(t\), so the trial-level lower-tail PPE increases strictly. When \(\tau>0\), the population likelihood ratio is the expectation of \(R(t)\) under the density proportional to \(K_j(t;r)\phi(t;\Delta,\tau^2)\). Increasing \(\Delta\) to \(\Delta'>\Delta\) reweights this density by a factor proportional to \(\exp\{(\Delta'-\Delta)t/\tau^2\}\). The covariance identity implies that the expectation decreases strictly with \(\Delta\). When \(\tau=0\), the ratio is \(R(\Delta)\). In both cases the other trial's fixed likelihood cancels, so the population lower-tail PPE increases strictly for either one or two trials.

\paragraph{Continuity and inversion.}
The binomial kernels are bounded by one, and \(K_j(t;r)\leq e^{d_{T_j}t}\), which is integrable under the normal hierarchy, as is the product of the two bounds. Dominated convergence and positive denominators give continuity for these endpoints. Normal conjugacy gives continuity in the continuous case. Strict monotonicity gives unique inverses on the respective ranges, and the minimum in the corollary follows by minimizing each argument separately. \hfill\(\square\)

\clearpage
\pdfbookmark[1]{Appendix B}{app-B}
\section*{Appendix B}
\label{app:heterogeneous}
\setlength{\abovedisplayskip}{11pt plus 2pt minus 3pt}
\setlength{\belowdisplayskip}{11pt plus 2pt minus 3pt}

This appendix derives the evidence mappings under homogeneous and heterogeneous treatment effects. As in the main text, \(\Delta\) is the population-level treatment effect, whereas \(\Delta_j\) and \(\Delta_S\) are trial-specific effects. The heterogeneity parameter is fixed throughout each mapping. The derivations below make explicit the reconstructed likelihoods and the matching condition that links \((q_1,q_2)\) to \(q_{12}\) and then to \(q_S\). Model parameters, the efficacy criterion, and trial-design inputs are suppressed in intermediate notation when their values are fixed. All posterior integrals are assumed finite with positive denominators.

\pdfbookmark[2]{B.1 Binary Endpoint}{app-B1}
\subsection*{B.1 Binary Endpoint}
\label{app:binary}

Write \(I(t)=[\max(0,-t),\min(1,1-t)]\) for \(-1<t<1\). Let \(f_0\) denote the \(\operatorname{Beta}(a_0,b_0)\) density and \(f_\kappa(v\mid p)\) the \(\operatorname{Beta}\{\kappa p,\kappa(1-p)\}\) density.

\paragraph{Induced prior.}
For independent arm probabilities with density \(f_0\), the transformation \((p_T,p_C)=(u+\Delta,u)\) has unit absolute Jacobian. Integrating over \(u\) and then conditioning on \(\Delta\) gives
\begin{align*}
\pi_0(\Delta)&=\int_{I(\Delta)} f_0(u+\Delta)f_0(u)\,du,\\
\pi_{C,0}(u\mid\Delta)&=
\frac{f_0(u+\Delta)f_0(u)}{\pi_0(\Delta)},\qquad u\in I(\Delta).
\end{align*}
For \(a_0=b_0=1\), these reduce to \(\pi_0(\Delta)=1-|\Delta|\) and a uniform conditional density on \(I(\Delta)\).

Write \(B(v;x,n)=v^x(1-v)^{n-x}\) for the binomial likelihood kernel and \(\mathbf x_j=(x_{T_j},x_{C_j})\) for the response counts. In prospective calibration, \(x_{C_j}=n_{C_j}p_C^{\mathrm{ref}}\) and the treatment count is chosen to attain \(q_j\). Both inputs may be fractional. For retrospective analysis, use the observed counts in both arms.

\paragraph{Homogeneous treatment effects.}
Under Section~3.1, the risk difference \(\Delta\) is common to both trials. Conditional on \(\Delta\), the control probabilities \(p_{C_1}\) and \(p_{C_2}\) are independent with density \(\pi_C(u\mid\Delta)=\pi_{C,0}(u\mid\Delta)\). Integrating out each trial's control probability gives
\[
L_j(\Delta;\mathbf x_j)=\int_{I(\Delta)}
B(u+\Delta;x_{T_j},n_{T_j})B(u;x_{C_j},n_{C_j})
\pi_C(u\mid\Delta)\,du.
\]
For a likelihood \(L\) on the common risk difference, define
\[
\mathcal P(L)=
\frac{\int_\delta^1\pi_0(t)L(t)\,dt}{\int_{-1}^1\pi_0(t)L(t)\,dt}.
\]
At the specified control count, solve \(g_j(x_{T_j})=\mathcal P(L_j)=q_j\) over \(0\le x_{T_j}\le n_{T_j}\) for each attainable target. Conditional independence gives the joint likelihood \(L_1L_2\), so
\[
q_{12}=\mathcal P(L_1L_2),\qquad q_S=q_{12}.
\]
The prior on \(\Delta\) enters once. Substituting the two separately integrated likelihoods gives the expression in Section~3.1.

\paragraph{Heterogeneous treatment effects.}
Conditional on \((p_T,p_C)\), trial-specific arm probabilities are independent across trials and arms. Denote the beta function by \(\mathrm B(a,b)\). Integrating the arm-specific response probability gives
\begin{align*}
H_\kappa(p;x,n)
&=\int_0^1 B(v;x,n)f_\kappa(v\mid p)\,dv\\
&=\frac{\mathrm B\{\kappa p+x,\kappa(1-p)+n-x\}}
{\mathrm B\{\kappa p,\kappa(1-p)\}}.
\end{align*}
Binomial coefficients can be omitted because they do not depend on the response probabilities. Define
\[
A_j(p_T,p_C;\mathbf x_j,\kappa)
=H_\kappa(p_T;x_{T_j},n_{T_j})
 H_\kappa(p_C;x_{C_j},n_{C_j}).
\]
The population-level likelihood for a single trial is
\[
K_j(\Delta;\mathbf x_j,\kappa)
=\int_{I(\Delta)}
A_j(u+\Delta,u;\mathbf x_j,\kappa)
\pi_{C,0}(u\mid\Delta)\,du.
\]
Once the effective summaries \(\mathbf x_j\) have been determined as below, the joint contribution appearing in the main text is
\begin{equation}
\label{eq:binary-joint}
L_{12}^{\mathrm{eff}}(\Delta;q_1,q_2,\kappa)
=\int_{I(\Delta)}
\prod_{j=1}^2 A_j(u+\Delta,u;\mathbf x_j,\kappa)
\pi_{C,0}(u\mid\Delta)\,du.
\end{equation}
The product is inside the integral because both trials share the same population-level control probability \(u=p_C\). In general, this joint contribution is not the product of the separately integrated \(K_j\)'s. Hence
\[
q_{12}(\kappa)=
\frac{\int_\delta^1 \pi_0(\Delta)L_{12}^{\mathrm{eff}}(\Delta;q_1,q_2,\kappa)\,d\Delta}
{\int_{-1}^1 \pi_0(\Delta)L_{12}^{\mathrm{eff}}(\Delta;q_1,q_2,\kappa)\,d\Delta}.
\]

\paragraph{Trial-level likelihood reconstruction.}
The marginal prior for a trial-specific arm response probability is
\[
g_\kappa(v)=\int_0^1 f_\kappa(v\mid p)f_0(p)\,dp.
\]
The induced prior for a generic trial-specific risk difference \(t\), and the conditional prior for its control response probability, are
\begin{align*}
\pi_{\Delta,0}(t;\kappa)
&=\int_{I(t)}g_\kappa(v+t)g_\kappa(v)\,dv,\\
\pi_{C,\mathrm{loc}}(v\mid t;\kappa)
&=\frac{g_\kappa(v+t)g_\kappa(v)}{\pi_{\Delta,0}(t;\kappa)},\qquad v\in I(t).
\end{align*}
Here \(t\) is a dummy argument for a trial-specific effect, not the population parameter \(\Delta\). For a trial \(j\), let
\begin{align*}
\ell_j(t;\mathbf x_j,\kappa)
&=\int_{I(t)} B(v+t;x_{T_j},n_{T_j})B(v;x_{C_j},n_{C_j})
\pi_{C,\mathrm{loc}}(v\mid t;\kappa)\,dv,\\
F_j(\mathbf x_j;\kappa)
&=\frac{\int_\delta^1\pi_{\Delta,0}(t;\kappa)\ell_j(t;\mathbf x_j,\kappa)\,dt}
{\int_{-1}^1\pi_{\Delta,0}(t;\kappa)\ell_j(t;\mathbf x_j,\kappa)\,dt}.
\end{align*}
Thus \(F_j\) evaluates the trial-level PPE under the induced marginal prior.

For prospective calibration, specify a common reference control-arm response probability \(p_C^{\mathrm{ref}}\in(0,1)\) for the two pivotal trials and the planned single trial. The reference counts \(x_{C_j}=n_{C_j}p_C^{\mathrm{ref}}\) therefore depend on the control-arm sample sizes. The numerical illustrations use \(p_C^{\mathrm{ref}}=0.30\), as in the main text.

Choose the effective treatment count to solve
\begin{equation}
\label{eq:binary-calibration}
F_j\!\left((x_{T_j},x_{C_j});\kappa\right)=q_j,
\qquad 0\leq x_{T_j}\leq n_{T_j}.
\end{equation}

The control-arm response probability remains unknown in the model. The calibration equations for tabulated benchmarks are solved by bracketed root finding; smooth interpolation is used for dense evidence-mapping surfaces. A requested \(q_j\) must lie in the attainable range of \(F_j\) over the allowed counts; no matching reconstruction exists outside this range for the specified reference probability and design.

\paragraph{Projection to the one-trial PPE.}
For the planned one-trial configuration, construct \(K_S\), \(\ell_S\), and \(F_S\) by replacing the trial index \(j\) by \(S\). Its population-level PPE for candidate summaries \(\mathbf x_S\) is
\[
Q_{S,\Delta}(\mathbf x_S;\kappa)
=\frac{\int_\delta^1\pi_0(\Delta)K_S(\Delta;\mathbf x_S,\kappa)\,d\Delta}
{\int_{-1}^1\pi_0(\Delta)K_S(\Delta;\mathbf x_S,\kappa)\,d\Delta}.
\]

Using the same reference probability \(p_C^{\mathrm{ref}}\), set \(x_{C_S}=n_{C_S}p_C^{\mathrm{ref}}\) and define \(\mathbf x_S=(x_{T_S},x_{C_S})\). Determine \(x_{T_S}\in[0,n_{T_S}]\) from the population-level matching condition
\begin{equation}
\label{eq:binary-match}
Q_{S,\Delta}(\mathbf x_S;\kappa)=q_{12}(\kappa).
\end{equation}
This step likewise requires the target to lie in the attainable population-level PPE range for the one-trial configuration. The effective likelihood in the main text is then
\[
L_{S,\Delta}^{\mathrm{eff}}(\Delta_S;q_{12}(\kappa),\kappa)
=\ell_S(\Delta_S;\mathbf x_S,\kappa),
\]
and the projected PPE is
\[
q_S(\kappa)=F_S(\mathbf x_S;\kappa).
\]

Equations~\eqref{eq:binary-joint}--\eqref{eq:binary-match} define the full mapping. The single-trial PPE threshold \(q_S\) is obtained by matching the population-level PPE \(q_{12}\) under the hierarchical model for the specified single-trial design. For retrospective analysis, the likelihood formulas can be evaluated directly using the observed responder counts. Reconstruction using a reference probability need not reproduce the posterior based on those observed counts.

\paragraph{Limiting model.}
As \(\kappa\to\infty\), \(H_\kappa(p;x,n)\to B(p;x,n)\) and \(\Delta_j=\Delta\) in the limit. For fixed effective summaries, the limiting joint likelihood is
\[
\int_{I(\Delta)}\prod_{j=1}^2
 B(u+\Delta;x_{T_j},n_{T_j})
 B(u;x_{C_j},n_{C_j})
\pi_{C,0}(u\mid\Delta)\,du.
\]
This limit imposes shared arm-level response probabilities across trials. The homogeneous model in the main text instead allows separate trial-specific control probabilities conditional on a common risk difference. The two mappings therefore correspond to different nuisance-parameter assumptions and should not be identified without aligning those assumptions. Within the limiting shared-arm model, the population-level and trial-specific treatment effects coincide, yielding \(q_S=q_{12}\).

\pdfbookmark[2]{B.2 Continuous Endpoint}{app-B2}
\subsection*{B.2 Continuous Endpoint}
\label{app:continuous}

\paragraph{Trial-level reconstruction.}
Under the main-text hierarchy, integrating over \(\Delta\) gives \(\Delta_j\sim\operatorname{N}(m_0,S_0)\), where \(S_0=\tau_0^2+\tau^2\). Combining this marginal prior with \(\hat\Delta_j\mid\Delta_j\sim\operatorname{N}(\Delta_j,s_j^2)\) yields
\[
\Delta_j\mid\hat\Delta_j\sim\operatorname{N}(\widetilde m_j,\widetilde v_j),
\qquad
\widetilde v_j=(S_0^{-1}+s_j^{-2})^{-1},
\qquad
\widetilde m_j=\widetilde v_j\left(\frac{m_0}{S_0}+\frac{\hat\Delta_j}{s_j^2}\right).
\]
A tilde distinguishes these trial-level posterior quantities from the homogeneous quantities in the main text. Since \(q_j=\Phi\{(\widetilde m_j-\delta)/\sqrt{\widetilde v_j}\}\), writing \(z_j=\Phi^{-1}(q_j)\) gives
\begin{equation}
\label{eq:normal-effective}
\hat\Delta_j^{\mathrm{eff}}(q_j;s_j^2,\tau^2)
=s_j^2\left\{\frac{\delta+\sqrt{\widetilde v_j}\,z_j}{\widetilde v_j}
-\frac{m_0}{S_0}\right\}.
\end{equation}

\paragraph{Population-level synthesis.}
The integrated trial likelihood is \(\hat\Delta_j\mid\Delta\sim\operatorname{N}(\Delta,s_j^2+\tau^2)\). The posterior based on both reconstructed summaries has variance and mean
\begin{align*}
V_{12}&=\left\{\tau_0^{-2}+\sum_{j=1}^2(s_j^2+\tau^2)^{-1}\right\}^{-1},\\
M_{12}&=V_{12}\left\{\frac{m_0}{\tau_0^2}
+\sum_{j=1}^2\frac{\hat\Delta_j^{\mathrm{eff}}}{s_j^2+\tau^2}\right\}.
\end{align*}
Therefore,
\begin{align*}
q_{12}(\tau^2)
&=\Phi\left(\frac{M_{12}-\delta}{\sqrt{V_{12}}}\right)\\
&=\Phi\left[\sqrt{V_{12}}\left\{\tau_0^{-2}(m_0-\delta)
+\sum_{j=1}^2\frac{\hat\Delta_j^{\mathrm{eff}}-\delta}{s_j^2+\tau^2}\right\}\right],
\end{align*}
which is the expression in the main text.

\paragraph{Projection to the one-trial PPE.}
Let \(W_S=s_S^2+\tau^2\). For a candidate one-trial summary \(\hat\Delta_S\), the population-level posterior variance and mean are
\[
V_{S,\Delta}=(\tau_0^{-2}+W_S^{-1})^{-1},
\qquad
M_{S,\Delta}=V_{S,\Delta}\left(\frac{m_0}{\tau_0^2}+\frac{\hat\Delta_S}{W_S}\right).
\]
With \(z_{12}=\Phi^{-1}\{q_{12}(\tau^2)\}\), equality of the population-level PPEs requires \(M_{S,\Delta}=\delta+\sqrt{V_{S,\Delta}}\,z_{12}\). Solving for the one-trial summary gives
\[
\hat\Delta_S^{\mathrm{eff}}
=W_S\left\{\frac{\delta+\sqrt{V_{S,\Delta}}\,z_{12}}{V_{S,\Delta}}
-\frac{m_0}{\tau_0^2}\right\}.
\]
Its trial-level posterior is \(\operatorname{N}(\widetilde m_S,\widetilde v_S)\), where
\[
\widetilde v_S=(S_0^{-1}+s_S^{-2})^{-1},
\qquad
\widetilde m_S=\widetilde v_S\left(\frac{m_0}{S_0}
+\frac{\hat\Delta_S^{\mathrm{eff}}}{s_S^2}\right).
\]
Substitution and collection of the terms in \(z_{12}\) and \(\delta-m_0\) yield
\begin{align*}
\frac{\widetilde m_S-\delta}{\sqrt{\widetilde v_S}}
={}&\sqrt{\frac{(\tau_0^2+\tau^2)(s_S^2+\tau^2)}{\tau_0^2s_S^2}}\,z_{12}\\
&+\frac{\tau^2(\delta-m_0)}{\tau_0^2}
\sqrt{\frac{\tau_0^2+s_S^2+\tau^2}{s_S^2(\tau_0^2+\tau^2)}}.
\end{align*}
Applying \(\Phi\) gives the main-text formula for \(q_S(\tau^2)\). For positive sampling and prior variances and \(q_{12}\in(0,1)\), the matched normal summary is finite and unique.

When \(\tau^2=0\), \(\widetilde v_j=v_j\), \(V_{12}=v_{12}\), and substitution of \eqref{eq:normal-effective} gives the homogeneous expression
\[
q_{12}=\Phi\left[\sqrt{v_{12}}\left\{
\frac{\Phi^{-1}(q_1)}{\sqrt{v_1}}+
\frac{\Phi^{-1}(q_2)}{\sqrt{v_2}}+
\tau_0^{-2}(\delta-m_0)\right\}\right].
\]
The projection also reduces to \(q_S=q_{12}\).

\clearpage
\pdfbookmark[2]{B.3 Time-to-Event Endpoint}{app-B3}
\subsection*{B.3 Time-to-Event Endpoint}
\label{app:tte}

\paragraph{Integrated Weibull likelihood.}
The treatment effect is the log hazard ratio, so smaller values indicate greater efficacy. Let \(E_{ij}\) indicate an observed event and retain the observed event or censoring time \(T_{ij}\) and treatment indicator \(Z_{ij}\) from the main text. Conditional on the fixed Weibull shape \(\nu\), define
\[
Y_{T_j}=\sum_{i:Z_{ij}=1}T_{ij}^{\nu},
\qquad
Y_{C_j}=\sum_{i:Z_{ij}=0}T_{ij}^{\nu},
\qquad
d_j=\sum_i E_{ij}=d_{T_j}+d_{C_j}.
\]
Under independent noninformative censoring, the likelihood terms involving \((\lambda_j,\Delta_j)\) are
\[
L_j(\lambda_j,\Delta_j)
\propto\lambda_j^{d_j}e^{d_{T_j}\Delta_j}
\exp\{-\lambda_j(Y_{C_j}+e^{\Delta_j}Y_{T_j})\}.
\]
Integrating against the shape--rate prior \(\lambda_j\sim\operatorname{Gamma}(a_\lambda,b_\lambda)\) gives
\begin{align*}
L_j^M(\Delta_j)
&\propto e^{d_{T_j}\Delta_j}
[b_\lambda+Y_{C_j}+e^{\Delta_j}Y_{T_j}]^{-(a_\lambda+d_j)}\\
&\propto e^{d_{T_j}\Delta_j}
[1+e^{\Delta_j}r_j]^{-(a_\lambda+d_j)},
\qquad r_j=\frac{Y_{T_j}}{b_\lambda+Y_{C_j}}.
\end{align*}
The proportionality factors do not depend on \(\Delta_j\) and cancel in posterior probabilities. Thus the data enter this likelihood through the arm-specific event counts and the exposure ratio \(r_j\); separate exposure quantities are not required once the ratio is specified.

\paragraph{Trial-level reconstruction.}
For fixed event counts and a generic trial-specific log hazard ratio \(t\), define
\[
K_j(t;r)=e^{d_{T_j}t}[1+e^t r]^{-(a_\lambda+d_j)},\qquad r>0.
\]
Under the hierarchical model, \(\Delta_j\sim\operatorname{N}(m_0,S_0)\), with \(S_0=\tau_0^2+\tau^2\). The trial-level PPE at a candidate ratio is
\[
F_j(r;\tau^2)
=\frac{\int_{-\infty}^{\delta}\phi(t;m_0,S_0)K_j(t;r)\,dt}
{\int_{-\infty}^{\infty}\phi(t;m_0,S_0)K_j(t;r)\,dt}.
\]
The effective ratio in the main text is determined by
\begin{equation}
\label{eq:tte-calibration}
F_j\!\left(r_j^{\mathrm{eff}}(q_j;d_{T_j},d_{C_j},\tau^2);\tau^2\right)=q_j.
\end{equation}
This is a one-dimensional calibration, conveniently performed on the log-ratio scale. The requested PPE must belong to the attainable range for the fixed event counts and prior; the calibration is not extrapolated beyond that range.

\paragraph{Population-level synthesis.}
Integrating the reconstructed likelihood against the conditional distribution of the trial-specific effect gives
\begin{align*}
&M_j^{\mathrm{eff}}(\Delta;q_j,d_{T_j},d_{C_j},\tau^2)\\
&\qquad=\int_{-\infty}^{\infty}\phi(t;\Delta,\tau^2)
 K_j\!\left(t;r_j^{\mathrm{eff}}(q_j;d_{T_j},d_{C_j},\tau^2)\right)\,dt.
\end{align*}
The conditional independence of the trials given \(\Delta\) then yields
\[
q_{12}(\tau^2)
=\frac{\int_{-\infty}^{\delta}\phi(\Delta;m_0,\tau_0^2)
\prod_{j=1}^2M_j^{\mathrm{eff}}(\Delta;q_j,d_{T_j},d_{C_j},\tau^2)\,d\Delta}
{\int_{-\infty}^{\infty}\phi(\Delta;m_0,\tau_0^2)
\prod_{j=1}^2M_j^{\mathrm{eff}}(\Delta;q_j,d_{T_j},d_{C_j},\tau^2)\,d\Delta}.
\]

\paragraph{Projection to the one-trial PPE.}
For the planned one-trial event counts, define \(K_S(t;r)\) as above with index \(S\), and let
\[
M_S(\Delta;r,\tau^2)=\int_{-\infty}^{\infty}
\phi(t;\Delta,\tau^2)K_S(t;r)\,dt.
\]
The corresponding population-level PPE is
\[
Q_{S,\Delta}(r;\tau^2)
=\frac{\int_{-\infty}^{\delta}\phi(\Delta;m_0,\tau_0^2)M_S(\Delta;r,\tau^2)\,d\Delta}
{\int_{-\infty}^{\infty}\phi(\Delta;m_0,\tau_0^2)M_S(\Delta;r,\tau^2)\,d\Delta}.
\]
Solve for the effective ratio \(r_S^{\mathrm{eff}}=r_S^{\mathrm{eff}}(q_{12}(\tau^2);d_{T_S},d_{C_S},\tau^2)\) satisfying
\begin{equation}
\label{eq:tte-match}
Q_{S,\Delta}(r_S^{\mathrm{eff}};\tau^2)=q_{12}(\tau^2).
\end{equation}
As in the trial-level calibration, the target must lie in the attainable range of the population-level PPE for the one-trial configuration. Evaluating the trial-level probability at this matched ratio gives
\[
q_S(\tau^2)=
\frac{\int_{-\infty}^{\delta}\phi(t;m_0,\tau_0^2+\tau^2)K_S(t;r_S^{\mathrm{eff}})\,dt}
{\int_{-\infty}^{\infty}\phi(t;m_0,\tau_0^2+\tau^2)K_S(t;r_S^{\mathrm{eff}})\,dt},
\]
which is the main-text expression with \(t=\Delta_S\). All efficacy probabilities use the lower tail; the same specified \(m_0\) and \(\delta\) are retained throughout.

At \(\tau^2=0\), the conditional normal distribution is interpreted as a point mass, so \(M_j^{\mathrm{eff}}(\Delta)=K_j(\Delta;r_j^{\mathrm{eff}})\). This gives the homogeneous Weibull mapping and \(q_S=q_{12}\).

\paragraph{Computational sign convention.}
The implementation uses \(\theta_j=-\Delta_j\) and \(\mu=-\Delta\), so that larger values indicate greater efficacy. Accordingly, it evaluates the upper-tail event \(\theta_j>-\delta\), with prior mean \(-m_0\) and unchanged prior and heterogeneity variances. The manuscript's lower-tail probabilities and the code's upper-tail probabilities are therefore equivalent under this transformation. In the numerical illustrations, both the prior mean and efficacy criterion are zero.

\paragraph{Numerical implementation.}
For the Weibull examples, we split the integration interval \([-6,6]\) at the efficacy cutoff \(-\delta\) for both \(\theta_j\) and \(\mu\). We apply 16-point Gauss--Legendre quadrature on each subinterval of width at most \(0.5\). With \(\delta=0\), this gives 384 nodes per dimension. We integrate over the subintervals above the cutoff for the numerator of each PPE and over all subintervals for the denominator. For each point on the evidence surfaces, we refine the single-trial exposure until its population-level PPE agrees with the target to within \(10^{-10}\) on this grid.

\end{document}